\documentclass[onecolumn,aps,prd,preprintnumbers,showpacs,superscriptaddress,nofootinbib,amsmath,amssymb,floats,floatfix,showkeys,notitlepage,longbibliography]{revtex4-2}
\usepackage{comment}
\usepackage{lipsum}
\usepackage{graphicx}
\usepackage{subfigure}
\usepackage{palatino}
\usepackage{sans}
\usepackage{array}
\usepackage{hyperref}
\hypersetup{colorlinks=true,linkcolor=blue,urlcolor=blue,citecolor=blue}
\usepackage{orcidlink}
\usepackage[toc,page]{appendix}
\usepackage[normalem]{ulem}
\usepackage{adjustbox}
\usepackage{latexsym}
\usepackage{amsmath}
\usepackage{amssymb}
\usepackage{amsfonts}
\numberwithin{equation}{section}
\usepackage{mathrsfs}
\usepackage{physics}
\usepackage{dcolumn}
\usepackage{bm}
\usepackage{tikz}
\usetikzlibrary{decorations.pathmorphing}
\usepackage{pgfplots}
\pgfplotsset{compat=1.18}
\usepackage{bigints}
\usepackage{array,tabularx,multirow,booktabs}
\usepackage[tracking=true]{microtype}
\usepackage{soul} 
\SetTracking{}{500}
\SetTracking{encoding={*}, shape=sc}{40}
\UseRawInputEncoding 
\allowdisplaybreaks
\usepackage[utf8]{inputenc}
\usepackage{xcolor} 
\usepackage{babel}
\usepackage{etoolbox}

\begin{document} \sloppy

\title{Gravitational-wave-induced spin-up of an isolated Schwarzschild black hole}

\author{Reggie C. Pantig \orcidlink{0000-0002-3101-8591}}
\email{rcpantig@mapua.edu.ph}
\affiliation{Physics Department, School of Foundational Studies and Education, Map\'ua University, 658 Muralla St., Intramuros, Manila 1002, Philippines.}

\author{Ali \"Ovg\"un \orcidlink{0000-0002-9889-342X}}
\email{ali.ovgun@emu.edu.tr}
\affiliation{Physics Department, Eastern Mediterranean University, Famagusta, 99628 North
Cyprus via Mersin 10, T\"urkiye.}

\begin{abstract}
We investigate how an isolated, non-rotating Schwarzschild black hole of initial mass \(M_0\) can be turned into a rotating Kerr black hole purely through the absorption of an incident vacuum gravitational wave. Beginning from first principles, we prove that strictly axisymmetric vacuum gravitational waves cannot impart angular momentum because the Komar angular momentum is conserved across vacuum regions, establishing that non-axisymmetric azimuthal mode content with \(m \neq 0\) is indispensable for spin-up. Within second-order black hole perturbation theory, we formulate an odd-parity dipole master function invariant under second-order gauge transformations with the first-order gauge fixed for the \(\ell' = 1, m' = 0\) sector, show that quadratic self-coupling of first-order \((\ell, m)\) and \((\ell, -m)\) modes generates a secular horizon torque, and explicitly reconstruct the late-time slowly rotating Kerr metric induced by a finite-duration quadrupolar wavepacket. We then extend the analysis to an adiabatic quasi-static evolution along the nonlinear Kerr family under a sustained monochromatic gravitational wave. Eliminating the greybody transmission factor yields a spin-up trajectory exact within the adiabatic single-mode approximation, a sharp bifurcation at the critical frequency \(M_0\omega = m/4\) separating peak-limited evolution from superradiant saturation, and a unified upper bound on the achievable Kerr spin within that approximation.
\end{abstract}


\maketitle

\section{Introduction}\label{sec1}
Understanding how black holes exchange energy and angular momentum with incident gravitational radiation lies at the heart of relativistic gravitation and gravitational-wave astrophysics. Whenever a vacuum gravitational wave impinges upon a black hole, part of the incident flux is scattered back to future null infinity while the remainder crosses the event horizon, altering the mass and spin of the hole \cite{Leite:2017zyb,Bautista:2024emt}. In binary black hole inspirals, this horizon absorption mechanism manifests as tidal heating, which drains orbital energy and angular momentum into the component horizons and leaves measurable phase imprints on gravitational waveforms \cite{Datta:2020rvo,Datta:2023wsn,Datta:2024vll,Mukherjee:2025wxa}. Similar absorptive dynamics govern the scattering of massless bosonic fields off both non-rotating and rotating black holes, where the finite-wavelength absorption cross section interpolates between low-frequency multipolar tunneling and the high-frequency geodesic capture limit \cite{Leite:2017zyb,Bautista:2024emt,Singh:2024nvx,Jha:2023vhn}.

Linearized black hole perturbation theory provides the primary analytical apparatus for describing the propagation and absorption of weak gravitational waves on a Schwarzschild background. Decoupling the linearized vacuum Einstein equations into odd-parity and even-parity sectors yields the celebrated Regge-Wheeler and Zerilli master wave equations, whose scattering solutions determine the complex reflection and transmission amplitudes for each multipole \cite{Mukkamala:2024dxf,Poisson:2025oic}. Recent advances have further clarified the structural relationship between the two parity sectors, including unified master-function formulations that map even-parity perturbations directly onto the Regge-Wheeler potential \cite{Mukkamala:2024dxf,Poisson:2025oic}. However, linear perturbation theory by itself cannot capture the backreaction of the absorbed gravitational wave on the background geometry. Determining how the spacetime metric dynamically transitions from a static Schwarzschild black hole to a rotating Kerr black hole requires advancing to second order in the wave amplitude \cite{Gleiser:1995gx,Nicasio:2000ge,Spiers:2023mor}.

Second-order black hole perturbation theory has experienced rapid theoretical progress in recent years, driven both by extreme-mass-ratio inspiral modeling and by the discovery of quadratic quasinormal modes in black hole ringdowns \cite{Spiers:2023mor,Loutrel:2020wbw,Ripley:2020xby,Mitman:2022qdl,Cheung:2023vki}. At second order, the linearized Einstein operator acting on the second-order metric perturbation is sourced by a quadratic effective stress-energy tensor built from products of first-order fields \cite{Spiers:2023mor,Bucciotti:2024zyp,Fransen:2025cgv}. Explicit covariant and gauge-invariant formalisms on Schwarzschild spacetime have made it possible to decompose these quadratic mode couplings systematically across all spherical-harmonic channels, including the low-multipole sectors that encode shifts in mass and angular momentum \cite{Spiers:2023mor,BenAchour:2024skv}. While much of the recent literature focuses on radiative higher harmonics generated during post-merger ringdown \cite{Mitman:2022qdl,Cheung:2023vki,Bucciotti:2024zyp,Fransen:2025cgv}, the non-radiative odd-parity dipole sector provides the exact mathematical channel through which an incident non-axisymmetric gravitational wave imparts frame dragging to an initially non-rotating black hole.

Once a black hole acquires nonzero rotation, its interaction with sustained monochromatic radiation is fundamentally altered by rotational superradiance \cite{Brito:2015oca,Huang:2019xbu,Liu:2024qso}. Co-rotating bosonic modes whose frequency falls below the azimuthal-index-weighted horizon angular velocity threshold extract rotational energy and angular momentum from the black hole rather than being absorbed, leading to a natural saturation boundary for wave-driven spin-up \cite{Brito:2015oca,Leite:2017zyb}. Closely connected to this saturation threshold is the weak cosmic censorship conjecture, which asserts that a black hole cannot be spun past the extremal Kerr limit to expose a naked singularity \cite{Sorce:2017dst,Ahmad:2025kjg}. Modern analyses based on covariant phase space and second-order variational identities confirm that Kerr-Newman black holes cannot be overspun by test bodies or classical fields once backreaction is properly accounted for \cite{Sorce:2017dst,Ahmad:2025kjg}.

Despite the extensive body of work on linearized gravitational-wave absorption, second-order Schwarzschild perturbations, and Kerr superradiance, a unified analytical framework that connects the explicit second-order perturbative metric transition of an isolated Schwarzschild black hole directly to its nonlinear adiabatic spin-up trajectory and saturation limits remains valuable for both pedagogical clarity and theoretical completeness. In the present work, we develop such a self-contained analytical framework. We bridge the perturbative regime, where a finite-duration non-axisymmetric wavepacket induces a slowly rotating Kerr geometry at second order, with the adiabatic quasi-static regime, where a sustained monochromatic gravitational wave drives the black hole along the nonlinear Kerr family up to the spin-up limit of the adiabatic model.

The remainder of this paper is organized as follows. In Section \ref{sec2}, we introduce the Schwarzschild background geometry, establish the perturbative Einstein hierarchy, and prove the exact axisymmetric no-go theorem forbidding spin-up by axisymmetric vacuum gravitational waves. In Section \ref{sec3}, we review the first-order non-axisymmetric Regge-Wheeler and Zerilli master equations, derive exact flux conservation via Wronskian invariance, and obtain the low-frequency analytic transmission factor. In Section \ref{sec4}, we formulate the gauge-invariant odd-parity dipole master function at second order, derive its sourced field equations, and establish the quadratic mode-coupling mechanism that drives horizon torque. In Section \ref{sec5}, we complete the perturbative analysis by integrating the horizon fluxes for a finite-duration quadrupolar wavepacket and explicitly reconstructing the late-time slowly rotating Kerr metric. In Section \ref{sec6}, we extend the framework to adiabatic quasi-static evolution along the nonlinear Kerr family, derive the exact spin-up trajectory, and classify the bifurcation separating peak-limited evolution from superradiant saturation. In Section \ref{sec7}, we verify cross-consistency between the perturbative and adiabatic regimes, examine asymptotic limits and horizon-area growth, and delineate the domain of validity of the formalism. Finally, in Section \ref{sec8}, we summarize our conclusions and outline future research directions. Throughout this paper, we adopt geometric units in which \(G = c = 1\), employ the metric signature \((-,+,+,+)\), and denote four-dimensional spacetime indices by Greek letters \(\mu, \nu, \alpha, \beta \in \{t, r, \theta, \phi\}\).

\section{Background Geometry, Perturbative Hierarchy, and Axisymmetric No-Go Theorem} \label{sec2}
\subsection{Schwarzschild Background and Perturbative Expansion}
We begin with an isolated, non-rotating Schwarzschild black hole of initial mass \(M_0 > 0\) and initial angular momentum \(J_0 = 0\). In standard Schwarzschild coordinates \((t, r, \theta, \phi)\), the background line element is given by \cite{Spiers:2023mor}
\begin{equation}
ds_{(0)}^2 = g^{(0)}_{\mu\nu}\,dx^\mu dx^\nu = -f(r)\,dt^2 + f(r)^{-1}\,dr^2 + r^2\left(d\theta^2 + \sin^2\theta\,d\phi^2\right), \label{2.1}
\end{equation}
where the radial metric function is defined as
\begin{equation}
f(r) = 1 - \frac{2M_0}{r}, \label{2.2}
\end{equation}
with the event horizon located at \(r = 2M_0\). For the subsequent wave-scattering analysis, we introduce the tortoise coordinate \(r_* \in (-\infty, +\infty)\) via the differential relation \cite{Poisson:2025oic}
\begin{equation}
\frac{dr_*}{dr} = \frac{1}{f(r)}, \label{2.3}
\end{equation}
which integrates directly to
\begin{equation}
r_*(r) = r + 2M_0 \ln\left(\frac{r}{2M_0} - 1\right). \label{2.4}
\end{equation}
In this coordinate, the event horizon lies at \(r_* \to -\infty\) while spatial infinity corresponds to \(r_* \to +\infty\). Except in the exact symmetry argument below, we denote the covariant derivative compatible with the background metric \(g^{(0)}_{\mu\nu}\) by \(\nabla_\mu\).

To describe a weak vacuum gravitational wave impinging upon the Schwarzschild background, we introduce a dimensionless bookkeeping parameter \(\epsilon \ll 1\) measuring the wave amplitude and expand the full spacetime metric \(g_{\mu\nu}\) through second order \cite{Gleiser:1995gx,Spiers:2023mor}
\begin{equation}
g_{\mu\nu} = g^{(0)}_{\mu\nu} + \epsilon\, h^{(1)}_{\mu\nu} + \epsilon^2\, h^{(2)}_{\mu\nu} + \mathcal{O}(\epsilon^3). \label{2.5}
\end{equation}
Substituting Eq. \eqref{2.5} into the vacuum Einstein field equations \(G_{\mu\nu}[g] = 0\) and collecting powers of \(\epsilon\) produces the standard perturbative hierarchy \cite{Gleiser:1995gx,Spiers:2023mor}
\begin{align}
G^{(0)}_{\mu\nu}\big[g^{(0)}\big] &= 0, \label{2.6} \\
G^{(1)}_{\mu\nu}\big[h^{(1)}\big] &= 0, \label{2.7} \\
G^{(1)}_{\mu\nu}\big[h^{(2)}\big] &= -G^{(2)}_{\mu\nu}\big[h^{(1)}, h^{(1)}\big]. \label{2.8}
\end{align}
Here \(G^{(1)}_{\mu\nu}\) denotes the linearized Einstein operator evaluated on the Schwarzschild background, and \(G^{(2)}_{\mu\nu}[h^{(1)}, h^{(1)}]\) denotes the quadratic Einstein operator bilinear in the first-order metric perturbation \(h^{(1)}_{\mu\nu}\). Defining the effective gravitational stress-energy tensor
\begin{equation}
T^{\text{eff}}_{\mu\nu}\big[h^{(1)}, h^{(1)}\big] \equiv -\frac{1}{8\pi}\, G^{(2)}_{\mu\nu}\big[h^{(1)}, h^{(1)}\big], \label{2.9}
\end{equation}
allows us to rewrite Eq. \eqref{2.8} in the sourced linearized form
\begin{equation}
G^{(1)}_{\mu\nu}\big[h^{(2)}\big] = 8\pi\, T^{\text{eff}}_{\mu\nu}\big[h^{(1)}, h^{(1)}\big]. \label{2.10}
\end{equation}
The relation in Eq. \eqref{2.10} makes transparent how a first-order vacuum gravitational wave acts as an effective stress-energy source for the second-order metric backreaction \(h^{(2)}_{\mu\nu}\).

\subsection{Exact Axisymmetric No-Go Theorem}
Before solving the linearized wave equations in Eq. \eqref{2.7}, we establish an exact symmetry obstruction that constrains the angular structure of any gravitational wave capable of spinning up a Schwarzschild black hole. Consider a smooth, four-dimensional vacuum spacetime \((\mathcal{M}, g_{\mu\nu})\) satisfying \(R_{\mu\nu} = 0\) that admits an axial Killing vector field \(\xi^\mu = (\partial_\phi)^\mu\). In this subsection, \(\nabla_\mu\) denotes the covariant derivative of the full metric and the axial Killing field has orbits of period \(2\pi\). By definition, \(\xi^\mu\) obeys Killing's equation
\begin{equation}
\nabla_\mu \xi_\nu + \nabla_\nu \xi_\mu = 0. \label{2.11}
\end{equation}
Taking the trace of Eq. \eqref{2.11} immediately implies that \(\xi^\mu\) is divergence-free,
\begin{equation}
\nabla_\nu \xi^\nu = 0. \label{2.12}
\end{equation}
On any closed, orientable two-sphere \(S\) embedded in \(\mathcal{M}\), the Komar angular momentum associated with the axial Killing vector \(\xi^\mu\) is defined by the surface integral
\begin{equation}
J_K(S) = -\frac{1}{16\pi} \oint_S \nabla^\mu \xi^\nu \, dS_{\mu\nu}, \label{2.13}
\end{equation}
where \(dS_{\mu\nu}\) is the oriented antisymmetric surface element, with the sign chosen so that positive Kerr rotation has positive Komar angular momentum.

Let \(\Sigma\) be a smooth, compact, orientable three-dimensional hypersurface with boundary \(\partial\Sigma = S_2 \cup (-S_1)\), where \(S_1\) and \(S_2\) are two closed two-spheres. Because Eq. \eqref{2.11} ensures that \(\nabla^\mu \xi^\nu\) is antisymmetric in its indices, applying Stokes' theorem to Eq. \eqref{2.13} across \(\Sigma\) yields
\begin{equation}
J_K(S_2) - J_K(S_1) = -\frac{1}{8\pi} \int_\Sigma \nabla_\nu\!\left(\nabla^\mu \xi^\nu\right) d\Sigma_\mu. \label{2.14}
\end{equation}
To evaluate the integrand of Eq. \eqref{2.14}, we invoke the Ricci identity for the commutator of covariant derivatives acting on the vector field \(\xi^\nu\),
\begin{equation}
\left(\nabla_\nu \nabla_\alpha - \nabla_\alpha \nabla_\nu\right) \xi^\nu = R^\nu{}_{\sigma\nu\alpha}\, \xi^\sigma = R_{\sigma\alpha}\, \xi^\sigma. \label{2.15}
\end{equation}
Substituting the divergence-free condition Eq. \eqref{2.12} into the left-hand side of Eq. \eqref{2.15} eliminates the second term identically, leaving
\begin{equation}
\nabla_\nu \nabla_\alpha \xi^\nu = R_{\alpha\sigma}\, \xi^\sigma. \label{2.16}
\end{equation}
Raising the free index \(\alpha\) with the inverse metric \(g^{\mu\alpha}\) gives
\begin{equation}
\nabla_\nu \nabla^\mu \xi^\nu = R^\mu{}_\sigma\, \xi^\sigma. \label{2.17}
\end{equation}
In a vacuum spacetime, the Ricci tensor vanishes identically (\(R_{\mu\nu} = 0\)), so the right-hand side of Eq. \eqref{2.17} is zero everywhere on \(\Sigma\). Substituting \(\nabla_\nu \nabla^\mu \xi^\nu = 0\) into Eq. \eqref{2.14} yields exact conservation of the Komar angular momentum,
\begin{equation}
J_K(S_2) = J_K(S_1). \label{2.18}
\end{equation}

The physical consequence of Eq. \eqref{2.18} is decisive. If an initially isolated Schwarzschild black hole with \(J_K = 0\) is illuminated by a strictly axisymmetric (\(m = 0\)) vacuum gravitational wave, the axial Killing vector \(\xi^\mu = (\partial_\phi)^\mu\) remains an exact symmetry of the full nonlinear spacetime. For homologous initial and later horizon sections connected through a vacuum region, the Komar angular momentum remains zero. Thus, no net axial angular momentum is deposited, and the final stationary black hole cannot acquire Kerr spin. Therefore, to turn an isolated Schwarzschild black hole into a rotating Kerr black hole using a vacuum gravitational wave, the incident wave must break axisymmetry and carry nonzero azimuthal mode content with \(m \neq 0\).

\section{First-Order Non-Axisymmetric Gravitational Perturbations and Scattering} \label{sec3}
\subsection{Odd-Parity and Even-Parity Master Equations}
Because the Schwarzschild background in Eq. \eqref{2.1} is spherically symmetric, any radiative first-order metric perturbation \(h^{(1)}_{\mu\nu}(t, r, \theta, \phi)\) solving Eq. \eqref{2.7} can be expanded in tensor spherical harmonics labeled by multipole integers \((\ell, m)\) with \(\ell \ge 2\) and \(-\ell \le m \le \ell\). We exclude independent first-order mass, spin, and center-of-mass perturbations. Under spatial inversion \((\theta, \phi) \to (\pi - \theta, \phi + \pi)\), the linearized field equations decouple completely into an odd-parity (axial) sector transforming as \((-1)^{\ell+1}\) and an even-parity (polar) sector transforming as \((-1)^\ell\) \cite{Franchini:2023xhd,Poisson:2025oic}. To obtain a real metric perturbation, the harmonic coefficients satisfy \(h_{j}^{\ell,-m}=(-1)^m h_{j}^{\ell m*}\) for each odd-parity coefficient (\(j=0,1\)), with analogous reality conditions in the even sector. A traveling mode with positive frequency and nonzero azimuthal index is paired with its negative-frequency conjugate, not with an independent counter-rotating positive-frequency mode. Nonzero \(m\) alone does not guarantee a nonzero net angular momentum for a superposition.

In the Regge-Wheeler gauge, a single \((\ell, m)\) odd-parity metric perturbation with \(\ell \ge 2\) is completely determined by two radial-temporal functions \(h_0^{\ell m}(t,r)\) and \(h_1^{\ell m}(t,r)\), with \(Y_{\ell m}\) the orthonormal scalar harmonics in the Condon-Shortley convention, according to \cite{Franchini:2023xhd,Spiers:2023mor}
\begin{align}
h^{(1,\text{odd})}_{t\theta} &= -\frac{h_0^{\ell m}(t, r)}{\sin\theta}\,\partial_\phi Y_{\ell m}(\theta, \phi), \label{3.1} \\
h^{(1,\text{odd})}_{t\phi} &= h_0^{\ell m}(t, r)\sin\theta\,\partial_\theta Y_{\ell m}(\theta, \phi), \label{3.2} \\
h^{(1,\text{odd})}_{r\theta} &= -\frac{h_1^{\ell m}(t, r)}{\sin\theta}\,\partial_\phi Y_{\ell m}(\theta, \phi), \label{3.3} \\
h^{(1,\text{odd})}_{r\phi} &= h_1^{\ell m}(t, r)\sin\theta\,\partial_\theta Y_{\ell m}(\theta, \phi), \label{3.4}
\end{align}
with all remaining odd-parity components equal to zero. Substituting Eqs. \eqref{3.1}-\eqref{3.4} into the linearized vacuum Einstein equations Eq. \eqref{2.7} yields the differential constraint \cite{Spiers:2023mor}
\begin{equation}
\partial_t h_0^{\ell m}(t, r) = f(r)\,\partial_r\!\left(f(r)\, h_1^{\ell m}(t, r)\right), \label{3.5}
\end{equation}
and permits the use of the Cunningham-Price-Moncrief odd-parity master variable
\begin{equation}
\Psi^{\text{odd}}_{\ell m}(t, r) \equiv \frac{2r}{(\ell-1)(\ell+2)}\left[\partial_r h_0^{\ell m}-\partial_t h_1^{\ell m}-\frac{2}{r}h_0^{\ell m}\right], \label{3.6}
\end{equation}
where the overall sign is a convention. In vacuum, \(f h_1^{\ell m}/r=\tfrac12\partial_t\Psi^{\text{odd}}_{\ell m}\) with this convention. The master variable satisfies the Regge-Wheeler wave equation \cite{OuldElHadj:2026esa,Shahzad:2026ekn}
\begin{equation}
\left[\frac{\partial^2}{\partial r_*^2} - \frac{\partial^2}{\partial t^2} - V_{\text{RW}}(r)\right]\Psi^{\text{odd}}_{\ell m}(t, r) = 0, \label{3.7}
\end{equation}
where the Regge-Wheeler effective potential is given by
\begin{equation}
V_{\text{RW}}(r) = f(r)\left[\frac{\ell(\ell + 1)}{r^2} - \frac{6M_0}{r^3}\right]. \label{3.8}
\end{equation}

In the complementary even-parity sector, let \(H_2^{\ell m}\) and \(K^{\ell m}\) denote the Regge-Wheeler-gauge coefficients defined by \(h^{(1,\mathrm{even})}_{rr}=f^{-1}H_2^{\ell m}Y_{\ell m}\) and \(h^{(1,\mathrm{even})}_{BC}=r^2 K^{\ell m}\gamma_{BC}Y_{\ell m}\), where \(\gamma_{BC}\) is the unit-sphere metric. The Zerilli-Moncrief variable is \(\Psi^{\mathrm{even}}_{\ell m}=\frac{2r}{\ell(\ell+1)}[K^{\ell m}+\frac{f}{\lambda+3M_0/r}(H_2^{\ell m}-r\partial_r K^{\ell m})]\), with \(\lambda=(\ell-1)(\ell+2)/2\). It obeys the wave equation \cite{OuldElHadj:2026esa,Shahzad:2026ekn}
\begin{equation}
\left[\frac{\partial^2}{\partial r_*^2} - \frac{\partial^2}{\partial t^2} - V_{\text{Z}}(r)\right]\Psi^{\text{even}}_{\ell m}(t, r) = 0. \label{3.9}
\end{equation}
The Zerilli effective potential reads \cite{OuldElHadj:2026esa}
\begin{equation}
V_{\text{Z}}(r) = \frac{2f(r)}{r^3(\lambda r + 3M_0)^2}\left[\lambda^2(\lambda + 1)r^3 + 3\lambda^2 M_0 r^2 + 9\lambda M_0^2 r + 9M_0^3\right]. \label{3.10}
\end{equation}
Although the potentials in Eqs. \eqref{3.8} and \eqref{3.10} have distinct algebraic forms, the odd-parity and even-parity wave equations are linked by the Chandrasekhar-Detweiler Darboux transformation, which preserves their scattering spectra identically \cite{Franchini:2023xhd,OuldElHadj:2026esa,Shahzad:2026ekn}.

\subsection{Horizon Boundary Conditions and Wronskian Flux Conservation}
Consider a monochromatic incident gravitational wave of frequency \(\omega > 0\) and azimuthal index \(m \neq 0\). Separating the time dependence as
\begin{equation}
\Psi_{\ell m}(t, r) = e^{-i\omega t}\,\psi_{\ell m}(r), \label{3.11}
\end{equation}
where \(\Psi_{\ell m}\) stands for either \(\Psi^{\text{odd}}_{\ell m}\) or \(\Psi^{\text{even}}_{\ell m}\) and \(V(r)\) denotes the corresponding effective potential from Eq. \eqref{3.8} or Eq. \eqref{3.10}, reduces the wave equation to the time-independent radial ordinary differential equation
\begin{equation}
\frac{d^2 \psi_{\ell m}}{dr_*^2} + \left[\omega^2 - V(r)\right]\psi_{\ell m} = 0. \label{3.12}
\end{equation}

Because \(V(r)\) decays exponentially as \(r_* \to -\infty\) near the event horizon and falls off as \(r^{-2}\) as \(r_* \to +\infty\) toward spatial infinity, the asymptotic solutions of Eq. \eqref{3.12} are plane waves in the tortoise coordinate \(r_*\). Physical causality at the future event horizon demands that no classical radiation emerge from inside the black hole, fixing a purely ingoing boundary condition at \(r_* \to -\infty\). For a unit-amplitude master wave incident from past null infinity, the scattering solution therefore takes the asymptotic form \cite{Leite:2017zyb}
\begin{equation}
\psi_{\ell m}(r_*) \sim
\begin{cases}
T_{\ell m}(\omega)\, e^{-i\omega r_*}, & r_* \to -\infty, \\[4pt]
e^{-i\omega r_*} + R_{\ell m}(\omega)\, e^{+i\omega r_*}, & r_* \to +\infty,
\end{cases} \label{3.13}
\end{equation}
where \(T_{\ell m}(\omega)\) and \(R_{\ell m}(\omega)\) denote the complex transmission and reflection amplitudes, respectively.

Since both \(\omega\) and \(V(r)\) are real-valued, the complex conjugate \(\psi^*_{\ell m}(r_*)\) is also a solution of Eq. \eqref{3.12}. We define the Wronskian of \(\psi^*_{\ell m}\) and \(\psi_{\ell m}\) with respect to \(r_*\) as
\begin{equation}
W\big[\psi^*_{\ell m}, \psi_{\ell m}\big] \equiv \psi^*_{\ell m}\,\frac{d\psi_{\ell m}}{dr_*} - \psi_{\ell m}\,\frac{d\psi^*_{\ell m}}{dr_*}. \label{3.14}
\end{equation}
Differentiating Eq. \eqref{3.14} with respect to \(r_*\) and substituting Eq. \eqref{3.12} together with its complex conjugate shows that the Wronskian is strictly conserved across the entire exterior spacetime,
\begin{equation}
\frac{d}{dr_*} W\big[\psi^*_{\ell m}, \psi_{\ell m}\big] = \psi^*_{\ell m}\left[V(r) - \omega^2\right]\psi_{\ell m} - \psi_{\ell m}\left[V(r) - \omega^2\right]\psi^*_{\ell m} = 0. \label{3.15}
\end{equation}
Evaluating Eq. \eqref{3.14} at both asymptotic boundaries using Eq. \eqref{3.13} gives
\begin{align}
\lim_{r_* \to -\infty} W\big[\psi^*_{\ell m}, \psi_{\ell m}\big] &= -2i\omega\,\left|T_{\ell m}(\omega)\right|^2, \label{3.16} \\
\lim_{r_* \to +\infty} W\big[\psi^*_{\ell m}, \psi_{\ell m}\big] &= -2i\omega\left(1 - \left|R_{\ell m}(\omega)\right|^2\right). \label{3.17}
\end{align}
Equating Eqs. \eqref{3.16} and \eqref{3.17} establishes exact unitarity of the scattering problem,
\begin{equation}
\left|R_{\ell m}(\omega)\right|^2 + \left|T_{\ell m}(\omega)\right|^2 = 1. \label{3.18}
\end{equation}
For these real, short-range scattering potentials, the horizon-ingoing Jost solution has a finite, nonzero incident coefficient at every positive real frequency. Normalizing this coefficient to unity ensures that \(\left|T_{\ell m}(\omega)\right|^2 > 0\) for every \(\omega > 0\). Thus, a strictly positive fraction of any incident \(m \neq 0\) gravitational wave is transmitted across the event horizon. Moreover, by their Darboux relation and its asymptotic plane-wave factors of equal modulus \cite{OuldElHadj:2026esa,Shahzad:2026ekn}, the greybody transmission factor is identical for both parity sectors and independent of the azimuthal index \(m\),
\begin{equation}
\left|T^{\text{odd}}_{\ell m}(\omega)\right|^2 = \left|T^{\text{even}}_{\ell m}(\omega)\right|^2 \equiv \Gamma_\ell(\omega). \label{3.19}
\end{equation}

\subsection{Low-Frequency Analytic Transmission Factor}
In the low-frequency regime \(M_0\omega \ll 1\), the wavelength of the incident gravitational wave is much larger than the Schwarzschild radius \(2M_0\). Joining the near-horizon, intermediate-zone, and far-zone asymptotic solutions of Eq. \eqref{3.12} yields the leading-order greybody transmission factor for a gravitational multipole \(\ell \ge 2\) \cite{Leite:2017zyb,Bautista:2024emt}
\begin{equation}
\Gamma_\ell(\omega) = 4\left[\frac{(\ell - 2)!\,(\ell + 2)!}{(2\ell)!\,(2\ell + 1)!!}\right]^2 (2 M_0 \omega)^{2\ell + 2} + \mathcal{O}\!\left((M_0\omega)^{2\ell + 3}\right). \label{3.20}
\end{equation}
The factor of four follows by normalizing the incident amplitude of the far-zone spherical Bessel solution. In detail, the horizon-regular static Regge-Wheeler solution normalized to unity at the horizon has leading large-radius term \(C_\ell (r/2M_0)^{\ell+1}\), with \(C_\ell=(2\ell)!/[(\ell-2)!(\ell+2)!]\). The far-zone regular solution with unit incident amplitude has leading modulus \(2(\omega r)^{\ell+1}/(2\ell+1)!!\) in the overlap region. Equating the leading coefficients gives Eq. \eqref{3.20}. Higher multipoles are suppressed at low frequency for comparable incident amplitudes. For the quadrupole, we obtain
\begin{equation}
\Gamma_2(\omega) = \frac{4}{225}(2M_0\omega)^6 + \mathcal{O}\!\left((M_0\omega)^7\right) = \frac{256}{225}(M_0\omega)^6 + \mathcal{O}\!\left((M_0\omega)^7\right). \label{3.21}
\end{equation}

\begin{figure}
\centering
\includegraphics[width=0.48\textwidth]{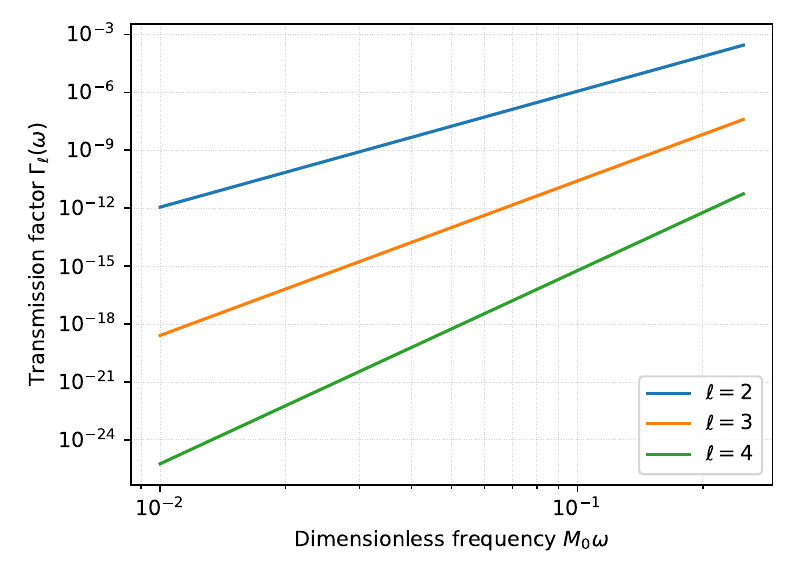}
\includegraphics[width=0.48\textwidth]{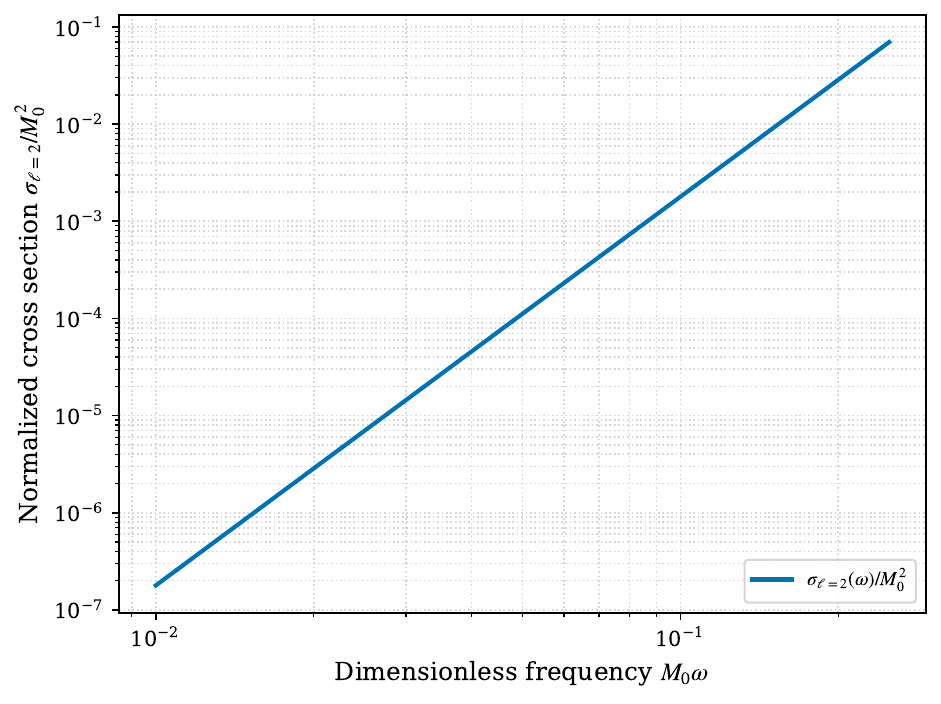}
\caption{Low-frequency gravitational-wave absorption by a Schwarzschild black hole. Panel (a) displays the leading-order greybody transmission factor \(\Gamma_\ell(\omega)\) from Eq. \eqref{3.20} for the multipoles \(\ell = 2, 3, 4\), illustrating the steep \((M_0\omega)^{2\ell+2}\) barrier suppression. Panel (b) shows the normalized quadrupolar absorption cross section \(\sigma_{\ell=2}(\omega)/M_0^2\) from Eq. \eqref{3.22}.}
\label{fig:greybody}
\end{figure}

As an immediate analytical consistency check on Eq. \eqref{3.21}, we compute the leading-order quadrupolar partial-wave absorption cross section of a Schwarzschild black hole for gravitational waves. Summing over all \(2\ell + 1 = 5\) degenerate azimuthal modes \(m \in \{-2, -1, 0, 1, 2\}\) at \(\ell = 2\) yields
\begin{equation}
\sigma_{\ell = 2}(\omega) = \frac{\pi}{\omega^2}\sum_{m = -2}^{2} \Gamma_2(\omega) = \frac{5\pi}{\omega^2}\left[\frac{256}{225}\left(M_0\omega\right)^6 + \mathcal{O}\!\left((M_0\omega)^7\right)\right] = \frac{256}{45}\pi M_0^6 \omega^4 + \mathcal{O}\!\left(M_0^7 \omega^5\right). \label{3.22}
\end{equation}
The relation in Eq. \eqref{3.22} agrees identically with the established leading-order Schwarzschild gravitational-wave absorption cross section obtained from Teukolsky partial-wave scattering \cite{Bautista:2024emt}, confirming the normalization of \(\Gamma_2(\omega)\) that will enter our second-order spin-up calculation. Figure \ref{fig:greybody} displays the steep multipolar hierarchy of \(\Gamma_\ell(\omega)\) for \(\ell = 2, 3, 4\) together with the resulting quadrupolar absorption cross section across the low-frequency regime, illustrating why the \(\ell = 2\) channel overwhelmingly governs horizon absorption when \(M_0\omega \ll 1\).

\section{Second-Order Odd-Parity Dipole Sector and Quadratic Mode Coupling} \label{sec4}
\subsection{Gauge-Invariant Angular-Momentum Master Function}
Spherical symmetry of the linearized Einstein operator \(G^{(1)}_{\mu\nu}\) in Eq. \eqref{2.10} allows us to decompose both the second-order metric perturbation \(h^{(2)}_{\mu\nu}\) and the effective source \(T^{\text{eff}}_{\mu\nu}\) into tensor spherical harmonics labeled by \((\ell', m')\) \cite{Spiers:2023mor,Bonetto:2021exn}. The angular momentum along the chosen azimuthal axis is encoded in the odd-parity dipole channel \((\ell\prime=1,m\prime=0)\). The other dipole components describe spin along transverse axes. We fix the first-order gauge throughout the second-order calculation and use regular horizon and asymptotically inertial gauges when evaluating physical charges.

For \(\ell' = 1, m' = 0\), the scalar spherical harmonic is \(Y_{10}(\theta, \phi) = \sqrt{\frac{3}{4\pi}}\cos\theta\), and the associated odd-parity vector spherical harmonic \(X^{10}_B = -\varepsilon_B{}^C D_C Y_{10}\) has components given below, where \(D_B\) is the unit-sphere covariant derivative and \(\varepsilon_{\theta\phi}=\sin\theta\) is its area form \cite{Bonetto:2021exn}
\begin{equation}
X^{10}_\theta = 0, \qquad X^{10}_\phi = \sin\theta\,\partial_\theta Y_{10}(\theta) = -\sqrt{\frac{3}{4\pi}}\sin^2\theta. \label{4.1}
\end{equation}
Because the odd-parity tensor spherical harmonic \(X^{10}_{BC}\) vanishes identically on the two-sphere for \(\ell' = 1\), the most general second-order odd-parity dipole metric perturbation is parameterized by only two radial-temporal functions \(\tilde{h}_0(t, r)\) and \(\tilde{h}_1(t, r)\),
\begin{equation}
h^{(2,\text{odd})}_{t\phi}(t, r, \theta) = \tilde{h}_0(t, r)\sin^2\theta, \qquad h^{(2,\text{odd})}_{r\phi}(t, r, \theta) = \tilde{h}_1(t, r)\sin^2\theta, \label{4.2}
\end{equation}
with the harmonic normalization absorbed into \(\tilde h_0\) and \(\tilde h_1\) and all remaining components in this sector equal to zero.

With the first-order gauge held fixed, an infinitesimal second-order diffeomorphism preserving the odd-parity dipole sector is generated by a single covector field
\begin{equation}
\xi^{(2)}_\mu = \left(0, 0, 0, \Lambda(t, r)\sin^2\theta\right), \label{4.3}
\end{equation}
where \(\Lambda(t, r)\) is an arbitrary smooth gauge function. Under the gauge transformation \(h^{(2)}_{\mu\nu} \to h^{(2)}_{\mu\nu} + \nabla_\mu \xi^{(2)}_\nu + \nabla_\nu \xi^{(2)}_\mu\), evaluating the covariant derivatives with the Schwarzschild Christoffel symbols \(\Gamma^\phi_{r\phi} = r^{-1}\) and \(\Gamma^\phi_{\theta\phi} = \cot\theta\) yields
\begin{align}
\delta h^{(2)}_{t\phi} &= \partial_t \xi^{(2)}_\phi = \left(\partial_t \Lambda\right)\sin^2\theta, \label{4.4} \\
\delta h^{(2)}_{r\phi} &= \partial_r \xi^{(2)}_\phi - 2\Gamma^\phi_{r\phi}\xi^{(2)}_\phi = r^2\,\partial_r\!\left(\frac{\Lambda}{r^2}\right)\sin^2\theta, \label{4.5} \\
\delta h^{(2)}_{\theta\phi} &= \partial_\theta \xi^{(2)}_\phi - 2\Gamma^\phi_{\theta\phi}\xi^{(2)}_\phi = \Lambda\left(2\sin\theta\cos\theta - 2\cot\theta\sin^2\theta\right) = 0. \label{4.6}
\end{align}
Dividing Eqs. \eqref{4.4} and \eqref{4.5} by \(r^2\sin^2\theta\) produces the compact transformation laws
\begin{equation}
\delta\!\left(\frac{\tilde{h}_0}{r^2}\right) = \partial_t\!\left(\frac{\Lambda}{r^2}\right), \qquad \delta\!\left(\frac{\tilde{h}_1}{r^2}\right) = \partial_r\!\left(\frac{\Lambda}{r^2}\right). \label{4.7}
\end{equation}
Since mixed partial derivatives commute, eliminating \(\Lambda(t, r)\) from Eq. \eqref{4.7} defines an angular-momentum master function invariant under the transformations in Eq. \eqref{4.7}
\begin{equation}
\mathcal{J}(t, r) \equiv \frac{r^4}{6}\left[\partial_r\!\left(\frac{\tilde{h}_0(t, r)}{r^2}\right) - \partial_t\!\left(\frac{\tilde{h}_1(t, r)}{r^2}\right)\right]. \label{4.8}
\end{equation}
To verify the physical normalization of Eq. \eqref{4.8}, consider a stationary slowly rotating Kerr perturbation with physical angular momentum \(J=\epsilon^2 J^{(2)}\) to the retained order, for which \(\tilde{h}_0=-2J^{(2)}/r\) and \(\tilde{h}_1=0\). Substituting these values directly into Eq. \eqref{4.8} yields
\begin{equation}
\mathcal{J}(t, r) = \frac{r^4}{6}\,\partial_r\!\left(-\frac{2J^{(2)}}{r^3}\right) = J^{(2)}. \label{4.9}
\end{equation}
Hence \(\epsilon^2\mathcal{J}\) has the normalization of the physical angular momentum in a stationary vacuum region. During the interaction it is a dipole charge coefficient in the fixed first-order gauge, rather than a fully gauge-invariant quasi-local angular momentum. A change of first-order gauge induces additional quadratic terms in the second-order metric and source.

\subsection{Sourced Field Equations and Covariant Integrability}
Projecting the effective stress-energy tensor \(T^{\text{eff}}_{\mu\nu}\) from Eq. \eqref{2.9} onto the odd-parity dipole harmonic defines two radial-temporal source functions \(\mathcal{T}_{t\phi}(t, r)\) and \(\mathcal{T}_{r\phi}(t, r)\),
\begin{equation}
\mathcal{T}_{A\phi}(t, r) \equiv \frac{3}{8\pi}\oint_{S^2} T^{\text{eff}}_{A\phi}(t, r, \theta, \phi)\,d\Omega, \label{4.10}
\end{equation}
where \(A\in\{t,r\}\), \(d\Omega=\sin\theta\,d\theta\,d\phi\), and the \(\ell' = 1, m' = 0\) component of the source takes the form \(T^{\text{eff},(1,0)}_{A\phi}(t, r, \theta) = \mathcal{T}_{A\phi}(t, r)\sin^2\theta\) by virtue of \(\oint_{S^2} \sin^2\theta\,d\Omega = 8\pi/3\).

Evaluating the linearized Einstein operator \(G^{(1)}_{\mu\nu}[h^{(2,\text{odd})}]\) on the Schwarzschild background for the metric perturbation in Eq. \eqref{4.2}, all components vanish identically except \((t,\phi)\) and \((r,\phi)\). For example, setting \(\tilde h_1=0\) in a stationary configuration gives \(G^{(1)}_{t\phi}=-(f/2)(\partial_r^2\tilde h_0-2\tilde h_0/r^2)\sin^2\theta\), fixing the radial sign. The general result is
\begin{align}
G^{(1)}_{t\phi}\big[h^{(2,\text{odd})}\big] &= -\frac{3f(r)}{r^2}\,\partial_r \mathcal{J}(t, r)\,\sin^2\theta, \label{4.11} \\
G^{(1)}_{r\phi}\big[h^{(2,\text{odd})}\big] &= -\frac{3}{r^2 f(r)}\,\partial_t \mathcal{J}(t, r)\,\sin^2\theta. \label{4.12}
\end{align}
Equating Eqs. \eqref{4.11} and \eqref{4.12} to \(8\pi\,T^{\text{eff},(1,0)}_{A\phi}\) in Eq. \eqref{2.10} and raising the index \(A\) using \(g^{(0)tt} = -f(r)^{-1}\) and \(g^{(0)rr} = f(r)\) yields the exact sourced dipole field equations
\begin{align}
\partial_r \mathcal{J}(t, r) &= -\frac{8\pi r^2}{3f(r)}\,\mathcal{T}_{t\phi}(t, r) = \oint_{S^2} T^{\text{eff}\,t}{}_{\phi}\,r^2\,d\Omega, \label{4.13} \\
\partial_t \mathcal{J}(t, r) &= -\frac{8\pi r^2 f(r)}{3}\,\mathcal{T}_{r\phi}(t, r) = -\oint_{S^2} T^{\text{eff}\,r}{}_{\phi}\,r^2\,d\Omega. \label{4.14}
\end{align}

Consistency of the coupled system Eqs. \eqref{4.13} and \eqref{4.14} requires the integrability condition \(\partial_t(\partial_r \mathcal{J}) - \partial_r(\partial_t \mathcal{J}) = 0\), which evaluates to
\begin{equation}
\partial_t\!\left(\partial_r \mathcal{J}\right) - \partial_r\!\left(\partial_t \mathcal{J}\right) = \oint_{S^2}\left[\partial_t\!\left(r^2 T^{\text{eff}\,t}{}_\phi\right) + \partial_r\!\left(r^2 T^{\text{eff}\,r}{}_\phi\right)\right]d\Omega = 0. \label{4.15}
\end{equation}
The second-order Bianchi identity together with Eq. \eqref{2.7} gives \(\nabla_\mu T^{\text{eff}\,\mu\nu}=0\). Contracting with the background axial Killing field defines the conserved vector current \(j^\mu=T^{\text{eff}\,\mu\nu}\xi_\nu=T^{\text{eff}\,\mu}{}_{\phi}\),
\begin{equation}
\nabla_\mu j^\mu = \frac{1}{\sqrt{-g^{(0)}}}\,\partial_\mu\!\left(\sqrt{-g^{(0)}}\,T^{\text{eff}\,\mu}{}_\phi\right) = 0. \label{4.16}
\end{equation}
Integrating Eq. \eqref{4.16} over the two-sphere with \(\sqrt{-g^{(0)}} = r^2\sin\theta\) reproduces Eq. \eqref{4.15} identically. Thus, covariant conservation of the quadratic gravitational stress-energy tensor guarantees exact integrability of \(\mathcal{J}(t, r)\).

\subsection{Azimuthal Selection Rule and Horizon Torque Sign}
To identify the sign of the physical horizon torque, consider a real-valued first-order monochromatic perturbation composed of a single \((\ell, m)\) mode with \(\ell \ge 2, m \neq 0\) and its complex conjugate \((\ell, -m)\),
\begin{equation}
h^{(1)}_{\mu\nu}(t, r, \theta, \phi) = \frac{1}{2}\left[\hat{h}^{(\ell m)}_{\mu\nu}(r, \theta)\,e^{-i\omega t + i m\phi} + \hat{h}^{(\ell m)*}_{\mu\nu}(r, \theta)\,e^{+i\omega t - i m\phi}\right]. \label{4.17}
\end{equation}
When Eq. \eqref{4.17} is substituted into the quadratic operator \(T^{\text{eff}}_{\mu\nu}[h^{(1)}, h^{(1)}]\), the product of azimuthal phases generates modes with \(m' = 2m\), \(m' = -2m\), and \(m' = 0\). Only the cross-terms pairing \((\ell, m)\) with \((\ell, -m)\) populate the axisymmetric \(m' = 0\) sector, and in those cross-terms the time factors \(e^{-i\omega t}\) and \(e^{+i\omega t}\) cancel identically, allowing a stationary quadratic source in the axisymmetric sector. Its dipole projection gives the axial angular-momentum channel.

The Isaacson short-wavelength stress tensor is not needed to establish the sign of the torque. In particular, a low-frequency wave is not rendered short-wavelength in a regular freely falling frame merely by the divergence of the Schwarzschild radial wave number. Instead, we use the canonical energy and angular-momentum fluxes of the radiative perturbation. For the monochromatic mode in Eq. \eqref{4.17}, the two Killing derivatives acting on its complex representative \(H_{\mu\nu}=\hat h^{(\ell m)}_{\mu\nu}e^{-i\omega t+im\phi}\) satisfy
\begin{equation}
\mathcal{L}_{\partial_\phi}H_{\mu\nu}=-\frac{m}{\omega}\mathcal{L}_{\partial_t}H_{\mu\nu}. \label{4.18}
\end{equation}
The time-averaged canonical radiative fluxes \cite{Munna:2023vds,Warburton:2025ymy} are bilinear in the perturbation and the corresponding Killing derivative, with opposite signs for the energy and angular-momentum generators. Thus, the absorbed angular momentum per unit horizon time equals \(m/\omega\) times the absorbed energy per unit horizon time. With the normalization of the radiative master variables introduced in Section \ref{sec3}, the Schwarzschild horizon energy flux is positive for any nonzero transmitted positive-frequency mode by Eq. \eqref{3.18}. Denoting the physical, time-averaged fluxes by \(\dot M_H\) and \(\dot J_H\), we obtain
\begin{equation}
\dot J_H=\frac{m}{\omega}\dot M_H. \label{4.19}
\end{equation}
For a nonzero incident mode with positive azimuthal index, the inward canonical angular-momentum flux satisfies
\begin{equation}
\dot J_H>0. \label{4.20}
\end{equation}
The opposite azimuthal orientation reverses the torque, while an axisymmetric mode carries no axial angular momentum. The canonical flux gives the secular change of the physical horizon charge. The local effective source in Eq. \eqref{2.9} is gauge dependent, and its instantaneous radial current need not coincide with a canonical radiative flux without the associated quadratic boundary terms. The integrated balance between stationary endpoints is independent of these terms in gauges preserving the asymptotic frame and settling to stationary representatives.

\section{Perturbative Metric Transition from Schwarzschild to Slowly Rotating Kerr} \label{sec5}
\subsection{Horizon Fluxes and Monochromatic Flux-Balance Identity}
Linking the first-order scattering problem of Section \ref{sec3} directly to the second-order odd-parity dipole equation Eq. \eqref{4.14} requires evaluating the energy and angular-momentum fluxes crossing the future event horizon \(\mathcal{H}^+\). Because the Schwarzschild time coordinate \(t\) becomes singular at \(r = 2M_0\), we introduce the ingoing Eddington-Finkelstein advanced time coordinate
\begin{equation}
v \equiv t + r_*, \label{5.1}
\end{equation}
which remains smooth across \(\mathcal{H}^+\) as \(r_* \to -\infty\) at fixed \(v\) \cite{Munna:2023vds}. Any purely ingoing first-order master function near the event horizon depends exclusively on \(v\),
\begin{equation}
\Psi_{\ell m}(t, r_*) \xrightarrow{r_* \to -\infty} \Psi^H_{\ell m}(v). \label{5.2}
\end{equation}
Using the master-function normalization of Section \ref{sec3}, we now write the leading quadratic radiative fluxes \(\dot M_H=dM_H/dv\) and \(\dot J_H=dJ_H/dv\). For a real traveling mode with nonzero \(m\), we let \(\Psi^H_{\ell m}\) denote the pair-normalized coefficient, equal to \(\sqrt{2}\) times the coefficient of the \(m\) harmonic in the full real expansion. Its conjugate partner contributes the same energy and angular momentum. With this convention, the two contributions are included once in the following expressions. For \(m=0\), we use the single real coefficient. The formulas for either parity are \cite{Munna:2023vds,Warburton:2025ymy}
\begin{align}
\dot{M}_H(v) &= \frac{\epsilon^2}{64\pi}\,\frac{(\ell + 2)!}{(\ell - 2)!}\left|\partial_v \Psi^H_{\ell m}(v)\right|^2, \label{5.3} \\
\dot{J}_H(v) &= -\frac{\epsilon^2}{64\pi}\,\frac{(\ell + 2)!}{(\ell - 2)!}\,\text{Re}\!\left[\big(\partial_v \Psi^{H*}_{\ell m}(v)\big)\big(im\Psi^H_{\ell m}(v)\big)\right], \label{5.4}
\end{align}
Here the factor \(im\) comes from differentiating the angular harmonic, not the radial-temporal master coefficient. For a superposition of independent harmonics or parities, the corresponding fluxes are summed.

For the monochromatic incident mode with pair-normalized amplitude \(A_{\ell m}\), the transmitted horizon field takes the form \(\Psi^H_{\ell m}(v) = A_{\ell m}\,T_{\ell m}(\omega)\,e^{-i\omega v}\). Differentiating with respect to \(v\) gives \(\partial_v\Psi^H_{\ell m}=-i\omega\Psi^H_{\ell m}\). Substituting these derivatives into Eqs. \eqref{5.3} and \eqref{5.4} and using \(\Gamma_\ell(\omega) = \left|T_{\ell m}(\omega)\right|^2\) from Eq. \eqref{3.19} yields
\begin{align}
\dot{M}_H &= \frac{\epsilon^2}{64\pi}\,\frac{(\ell + 2)!}{(\ell - 2)!}\,\omega^2 \left|A_{\ell m}\right|^2 \Gamma_\ell(\omega), \label{5.5} \\
\dot{J}_H &= -\frac{\epsilon^2}{64\pi}\,\frac{(\ell + 2)!}{(\ell - 2)!}\,\text{Re}\!\left[(+i\omega)(+im)\right]\left|A_{\ell m}\right|^2 \Gamma_\ell(\omega) = \frac{\epsilon^2}{64\pi}\,\frac{(\ell + 2)!}{(\ell - 2)!}\,m\omega\left|A_{\ell m}\right|^2 \Gamma_\ell(\omega). \label{5.6}
\end{align}
Taking the ratio of Eq. \eqref{5.6} to Eq. \eqref{5.5} eliminates the mode amplitude and greybody transmission factor completely, recovering the monochromatic flux-balance identity
\begin{equation}
\frac{\dot{J}_H}{\dot{M}_H} = \frac{m}{\omega}. \label{5.7}
\end{equation}

\subsection{Finite-Duration Wavepacket Spin-Up}
An eternal monochromatic wave on a fixed Schwarzschild background would give unbounded accumulated quadratic fluxes, eventually violating the perturbative expansion Eq. \eqref{2.5}. To obtain a well-defined transition from an isolated Schwarzschild black hole to a slowly rotating Kerr black hole within \(\mathcal{O}(\epsilon^2)\), we consider a temporally localized incident gravitational wavepacket arriving from past null infinity \(\mathcal{I}^-\),
\begin{equation}
\Psi^{\text{in}}_{\ell m}(v) = \int_{-\infty}^{+\infty}\frac{d\omega}{2\pi}\,\tilde{A}_{\ell m}(\omega)\,e^{-i\omega v}, \label{5.8}
\end{equation}
where \(\tilde{A}_{\ell m}(\omega)\) is a smooth, rapidly decaying spectral amplitude centered around a carrier frequency \(\omega_0 > 0\). By linearity of the first-order Regge-Wheeler and Zerilli equations in Section \ref{sec3}, each frequency component is transmitted across the potential barrier with amplitude \(T_{\ell m}(\omega)\), extended to negative frequencies by \(T_{\ell m}(-\omega)=T_{\ell m}(\omega)^*\). Hence, \(\Gamma_\ell(-\omega)=\Gamma_\ell(\omega)\). The horizon waveform is
\begin{equation}
\Psi^H_{\ell m}(v) = \int_{-\infty}^{+\infty}\frac{d\omega}{2\pi}\,T_{\ell m}(\omega)\,\tilde{A}_{\ell m}(\omega)\,e^{-i\omega v}. \label{5.9}
\end{equation}

Integrating the horizon fluxes Eqs. \eqref{5.3} and \eqref{5.4} over all advanced time \(v \in (-\infty, +\infty)\) and applying Plancherel's theorem converts the time integrals into exact frequency-space integrals for the total \(\mathcal{O}(\epsilon^2)\) absorbed mass \(\delta M\) and absorbed angular momentum \(\delta J\),
\begin{align}
\delta M &= \int_{-\infty}^{+\infty}\dot{M}_H(v)\,dv = \frac{\epsilon^2}{64\pi}\,\frac{(\ell + 2)!}{(\ell - 2)!}\int_{-\infty}^{+\infty}\frac{d\omega}{2\pi}\,\omega^2\,\Gamma_\ell(\omega)\left|\tilde{A}_{\ell m}(\omega)\right|^2, \label{5.10} \\
\delta J &= \int_{-\infty}^{+\infty}\dot{J}_H(v)\,dv = \frac{\epsilon^2}{64\pi}\,\frac{(\ell + 2)!}{(\ell - 2)!}\int_{-\infty}^{+\infty}\frac{d\omega}{2\pi}\,m\omega\,\Gamma_\ell(\omega)\left|\tilde{A}_{\ell m}(\omega)\right|^2. \label{5.11}
\end{align}
Setting \(m = 0\) in Eq. \eqref{5.11} immediately yields \(\delta J = 0\) for any spectral profile \(\tilde{A}_{\ell 0}(\omega)\), maintaining exact consistency with the axisymmetric no-go theorem of Section \ref{sec2}.

To obtain explicit closed-form expressions, we specialize to a dominant quadrupolar \((\ell = 2, m = 2)\) Gaussian wavepacket of carrier frequency \(\omega_0 > 0\) and temporal width \(\tau \gg \omega_0^{-1}\) in the narrow-band, low-frequency regime \(M_0\omega_0 \ll 1\). For this profile, the spectral density is sharply peaked around \(\omega_0\) according to
\begin{equation}
\left|\tilde{A}_{22}(\omega)\right|^2 = \sqrt{\pi}\,\tau\,A_{\rm G}^2 \exp\!\left[-\tau^2(\omega - \omega_0)^2\right], \label{5.12}
\end{equation}
where \(A_{\rm G}\) is the spectral normalization, with dimensions of length to the power \(3/2\), since \(\int |\tilde A_{22}|^2\,d\omega/(2\pi)=A_{\rm G}^2/2\). The master coefficient has dimensions of length. The spectral standard deviation is \(\sigma_\omega=1/(\sqrt{2}\tau)\). Substituting Eq. \eqref{5.12}, the combinatorial factor \((\ell + 2)!/(\ell - 2)! = 24\), and the low-frequency transmission factor from Eq. \eqref{3.21} with its even extension to negative frequencies into Eqs. \eqref{5.10} and \eqref{5.11}, and evaluating the narrow-band Gaussian integrals around \(\omega = \omega_0\), yields
\begin{align}
\delta M &= \frac{16}{75\pi}\,\epsilon^2 A_{\rm G}^2 M_0^6 \omega_0^8\left[1+\frac{14}{\omega_0^2\tau^2}+\mathcal{O}\!\left((\omega_0\tau)^{-4}+M_0\omega_0\right)\right], \label{5.13} \\
\delta J &= \frac{32}{75\pi}\,\epsilon^2 A_{\rm G}^2 M_0^6 \omega_0^7\left[1+\frac{21}{2\omega_0^2\tau^2}+\mathcal{O}\!\left((\omega_0\tau)^{-4}+M_0\omega_0\right)\right], \label{5.14}
\end{align}
Consequently, the final dimensionless Kerr spin parameter \(\chi_f \equiv J_f/M_f^2\) of the final stationary black hole (\(M_f=M_0+\delta M\) and \(J_f=\delta J\) to quadratic order) is
\begin{equation}
\chi_f = \frac{\delta J}{(M_0+\delta M)^2}+\mathcal{O}(\epsilon^3) = \frac{32}{75\pi}\,\epsilon^2 A_{\rm G}^2 M_0^4\omega_0^7\left[1+\frac{21}{2\omega_0^2\tau^2}+\mathcal{O}\!\left((\omega_0\tau)^{-4}+M_0\omega_0\right)\right]+\mathcal{O}(\epsilon^3). \label{5.15}
\end{equation}

\subsection{Late-Time Metric Reconstruction}
We reconstruct the stationary late-time metric through quadratic order. After the incident packet and reflected radiation have passed, the first-order perturbation and its derivatives decay in each compact exterior region, including the late-time limit of the curvature tails. Thus, in a gauge that settles to a stationary representative, the quadratic effective source tends to zero,
\begin{equation}
\lim_{t \to +\infty} T^{\text{eff}}_{\mu\nu}(t, r, \theta, \phi) = 0. \label{5.16}
\end{equation}
Substituting Eq. \eqref{5.16} into the exact odd-parity dipole field equations Eqs. \eqref{4.13} and \eqref{4.14} forces both partial derivatives of the dipole charge to tend to zero at late times,
\begin{equation}
\lim_{t\to+\infty}\partial_r\mathcal{J}(t,r)=0, \qquad \lim_{t\to+\infty}\partial_t\mathcal{J}(t,r)=0. \label{5.17}
\end{equation}
For the localized scattering solution with integrable late-time fluxes, \(\mathcal{J}\) settles to a constant \(\mathcal{J}_\infty\). The physical angular momentum changes from zero to the integrated canonical horizon flux of Eq. \eqref{5.11}. By the stationary normalization in Eq. \eqref{4.9},
\begin{equation}
\epsilon^2\mathcal{J}_\infty = \delta J. \label{5.18}
\end{equation}
The integrated energy flux fixes the even-parity monopole mass shift. We assume decay of the remaining radiative second-order multipoles and exclude independent stationary perturbations by horizon regularity and asymptotic flatness. The even-parity dipole can be removed by choosing the final rest and center-of-mass frame. For the single traveling quadrupole considered here, symmetry excludes transverse angular momentum.

To reconstruct the explicit late-time frame-dragging metric component \(h^{(2)}_{t\phi}\), we impose the stationary Boyer-Lindquist gauge condition \(\tilde{h}_1 = 0\) and substitute \(\mathcal{J}=\mathcal{J}_\infty\) into the master relation Eq. \eqref{4.8}, obtaining the elementary radial differential equation
\begin{equation}
\partial_r\!\left(\frac{\tilde{h}_0(r)}{r^2}\right) = \frac{6\,\delta J}{\epsilon^2 r^4}. \label{5.19}
\end{equation}
Integrating Eq. \eqref{5.19} with respect to \(r\) yields
\begin{equation}
\tilde{h}_0(r) = -\frac{2\,\delta J}{\epsilon^2 r} + C_0 r^2, \label{5.20}
\end{equation}
where \(C_0\) is an integration constant representing a rigid rotation of the asymptotic coordinate frame (a rotation at angular rate \(\epsilon^2 C_0\)). Imposing asymptotic flatness, \(\tilde{h}_0(r)/r^2 \to 0\) as \(r \to \infty\), sets \(C_0 = 0\) and uniquely determines the second-order frame-dragging perturbation,
\begin{equation}
\epsilon^2 h^{(2)}_{t\phi}(r, \theta) = -\frac{2\,\delta J}{r}\sin^2\theta. \label{5.21}
\end{equation}

\begin{figure}
\centering
\includegraphics[width=0.48\textwidth]{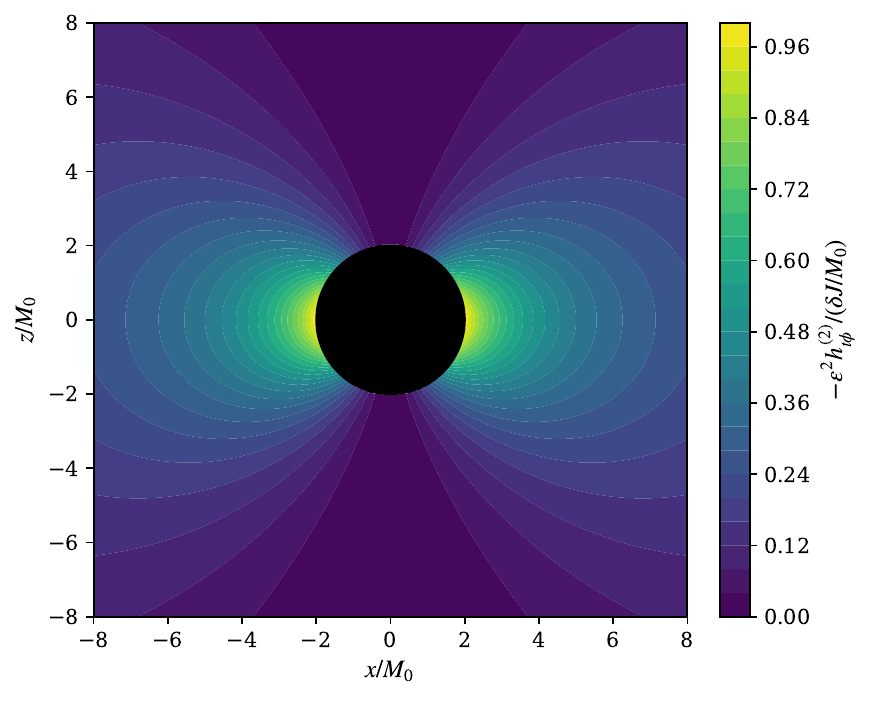}
\includegraphics[width=0.48\textwidth]{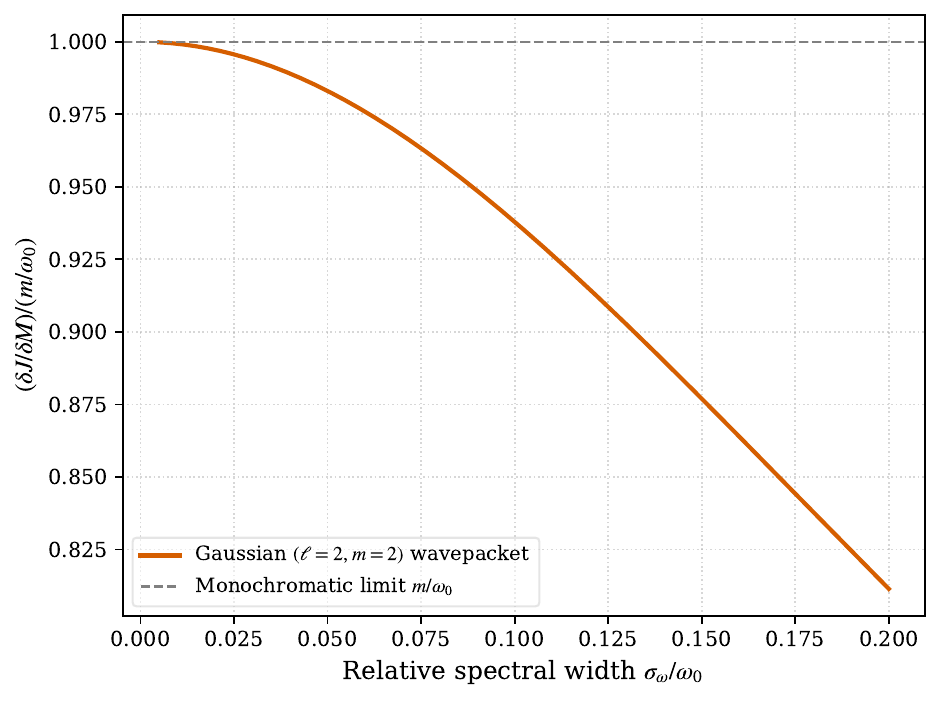}
\caption{Perturbative spin-up of an isolated Schwarzschild black hole by a finite-duration quadrupolar wavepacket. Panel (a) illustrates the meridional profile of the reconstructed late-time Kerr frame-dragging component \(-\epsilon^2 h^{(2)}_{t\phi}/(\delta J / M_0)\) outside the event horizon \(r = 2M_0\) from Eq. \eqref{5.21}. Panel (b) shows the finite-bandwidth spin-up efficiency \((\delta J / \delta M)/(m/\omega_0)\) for a Gaussian \((\ell = 2, m = 2)\) wavepacket as a function of the relative spectral width \(\sigma_\omega/\omega_0\), approaching the monochromatic limit Eq. \eqref{5.7} as \(\sigma_\omega/\omega_0 \to 0\).}
\label{fig:wavepacket_metric}
\end{figure}

Assembling the background metric Eq. \eqref{2.1}, the late-time monopole mass shift \(\delta M\), and the dipole frame-dragging term in Eq. \eqref{5.21}, we introduce \(a_f=J_f/M_f\). The late-time line element through quadratic order is
\begin{equation}
ds_{\text{final}}^2 = -\left(1 - \frac{2M_f}{r}\right)dt^2 + \left(1 - \frac{2M_f}{r}\right)^{-1}dr^2 - \frac{4M_f a_f}{r}\sin^2\theta\,dt\,d\phi + r^2\left(d\theta^2 + \sin^2\theta\,d\phi^2\right) + \mathcal{O}(\epsilon^3), \label{5.22}
\end{equation}
At the retained order, \(M_fa_f=\delta J\). Terms quadratic in \(a_f\) are of order \(\epsilon^4\), whereas a general perturbative expansion may contain cubic terms. The stationary metric in Eq. \eqref{5.22} is the Boyer-Lindquist Kerr metric to linear order in spin, valid on fixed exterior regions away from the shifted coordinate horizon. This identifies the final stationary geometry through second order under the stated decay and gauge conditions. Figure \ref{fig:wavepacket_metric} illustrates both the meridional structure of the reconstructed Kerr frame-dragging field Eq. \eqref{5.21} outside the event horizon and the finite-bandwidth spin-up efficiency \((\delta J / \delta M)/(m/\omega_0)\) for a Gaussian \((\ell = 2, m = 2)\) wavepacket, showing how the steep \(\omega^6\) greybody weighting favors higher-frequency spectral components and slightly depresses the ratio below its monochromatic value as the spectral width increases. In the narrow-band limit, the normalized ratio is \(1-7\sigma_\omega^2/\omega_0^2+\mathcal{O}((\sigma_\omega/\omega_0)^4+M_0\omega_0)\), as follows from Eqs. \eqref{5.13} and \eqref{5.14}.

\section{Adiabatic Quasi-Static Spin-Up to Finite Kerr Spin} \label{sec6}
\subsection{Timescale Separation and Kerr Flux-Balance Evolution}
Whereas a finite-duration wavepacket of amplitude \(\epsilon \ll 1\) induces an infinitesimal spin \(\chi_f = \mathcal{O}(\epsilon^2)\), driving an initially Schwarzschild black hole to finite dimensionless spin \(\chi=\mathcal{O}(1)\) requires a sustained, weak monochromatic vacuum gravitational wave of frequency \(\omega > 0\) and azimuthal index \(m > 0\). Because the horizon energy and angular-momentum fluxes scale as \(\mathcal{O}(\epsilon^2)\), the secular evolution timescale \(\tau_{\text{evol}}\) is set by the mass and spin variation rates. Away from vanishing fluxes and near-extremal effects, it scales as \(\epsilon^{-2}M\). We assume it is much longer than the wave period \(2\pi/\omega\) and the relevant relaxation timescale \(\tau_{\text{QNM}}\). Under this adiabatic quasi-static timescale separation, the black hole relaxes rapidly to a one-parameter sequence of Kerr spacetimes characterized by slowly varying mass \(M(v)\) and angular momentum \(J(v)\), with Kerr parameter \(a(v)=J(v)/M(v)\) and dimensionless spin
\begin{equation}
\chi(v) \equiv \frac{J(v)}{M(v)^2} = \frac{a(v)}{M(v)}, \label{6.1}
\end{equation}
lying in the sub-extremal interval \(0 \le \chi(v) < 1\). At any advanced time \(v\), the outer event horizon radius \(r_+(M, \chi)\) and horizon angular velocity \(\Omega_H(M, \chi)\) of the instantaneous Kerr geometry are given by \cite{Brito:2015oca,Vanhove:2026ofv}
\begin{align}
r_+(M, \chi) &= M\left(1 + \sqrt{1 - \chi^2}\right), \label{6.2} \\
\Omega_H(M, \chi) &= \frac{a}{2M r_+} = \frac{\chi}{2M\left(1 + \sqrt{1 - \chi^2}\right)}. \label{6.3}
\end{align}

On a Kerr background, the Teukolsky horizon flux-balance equations for a monochromatic \((\omega, \ell, m)\) gravitational wave preserve the exact monochromatic flux ratio established in Eq. \eqref{5.7} while introducing the superradiant factor \((\omega - m\Omega_H)\) into the energy absorption rate \cite{Leite:2017zyb,Brito:2015oca,Vanhove:2026ofv}
\begin{align}
\frac{dM}{dv} &= \mathcal{C}_{\ell m}(M, \chi, \omega)\,\omega\left[\omega - m\Omega_H(M, \chi)\right], \label{6.4} \\
\frac{dJ}{dv} &= \frac{m}{\omega}\,\frac{dM}{dv}, \label{6.5}
\end{align}
where \(\mathcal{C}_{\ell m}(M,\chi,\omega)\) is a nonnegative horizon-flux coefficient incorporating the incident amplitude and transmission normalization. We assume a nonzero incident mode and a positive, regular coefficient on the sub-extremal absorbing branch. All flux equations here are at leading adiabatic order, evaluated in the instantaneous Kerr geometry. Whenever \(\omega > m\Omega_H\), both \(dM/dv\) and \(dJ/dv\) are strictly positive, so the black hole absorbs energy and angular momentum. Whenever \(\omega = m\Omega_H\), both fluxes vanish simultaneously, marking the superradiant saturation threshold at which spin-up terminates.

\subsection{Exact Model-Independent Trajectory and Area Theorem}
Integrating Eq. \eqref{6.5} directly eliminates the flux coefficient without division by a potentially vanishing absorption rate. Using the initial Schwarzschild state \((M_0,J_0=0)\), we obtain the linear relation
\begin{equation}
J(M) = \frac{m}{\omega}\left(M - M_0\right). \label{6.6}
\end{equation}
Introducing the dimensionless mass ratio \(\mu \equiv M / M_0 \ge 1\) and the dimensionless azimuthal-index-to-frequency parameter
\begin{equation}
\alpha \equiv \frac{m}{M_0 \omega}, \label{6.7}
\end{equation}
we substitute Eq. \eqref{6.6} into Eq. \eqref{6.1} to obtain the adiabatic spin-up trajectory, independent of the flux coefficient
\begin{equation}
\chi(\mu) = \alpha\,\frac{\mu - 1}{\mu^2}. \label{6.8}
\end{equation}
The trajectory is exact within the fixed-frequency, fixed-azimuthal-index flux model, irrespective of multipole or polarization. It does not determine the time required to reach a given mass.

To verify thermodynamic consistency along the trajectory Eq. \eqref{6.8}, we invoke the first law of black hole mechanics, \(dM = \frac{\kappa}{8\pi}\,dA + \Omega_H\,dJ\), where \(\kappa > 0\) is the surface gravity and \(A = 8\pi M r_+\) is the event horizon area. Substituting Eqs. \eqref{6.4} and \eqref{6.5} into the first law yields the exact rate of horizon-area growth
\begin{equation}
\frac{\kappa}{8\pi}\,\frac{dA}{dv} = \left(1 - \frac{m\Omega_H}{\omega}\right)\frac{dM}{dv} = \mathcal{C}_{\ell m}(M, \chi, \omega)\left[\omega - m\Omega_H(M, \chi)\right]^2 \ge 0. \label{6.9}
\end{equation}
Thus, the event horizon area is non-decreasing throughout the entire adiabatic evolution, with \(dA/dv = 0\) on the positive-prefactor branch if and only if the black hole reaches the superradiant threshold \(\Omega_H = \omega / m\).

\subsection{Exact Bifurcation at \texorpdfstring{\(\alpha = 4\)}{} and Cosmic Censorship Bound}
To determine whether an evolving black hole encounters the superradiant threshold \(\Omega_H(M, \chi) = \omega / m\) and to compute the maximum achievable spin, we introduce the auxiliary spin variable \(u \in [0, 1)\) defined by
\begin{equation}
u \equiv \frac{\chi}{1 + \sqrt{1 - \chi^2}}. \label{6.10}
\end{equation}
Inverting Eq. \eqref{6.10} algebraically expresses both \(\chi\) and \(\sqrt{1 - \chi^2}\) as rational functions of \(u\),
\begin{align}
\chi &= \frac{2u}{1 + u^2}, \label{6.11} \\
\sqrt{1 - \chi^2} &= \frac{1 - u^2}{1 + u^2}. \label{6.12}
\end{align}
In terms of \(u\), \(\mu\), and \(\alpha\), the horizon angular velocity Eq. \eqref{6.3} simplifies to \(\Omega_H = u / (2M_0 \mu)\). Consequently, the superradiant saturation condition \(\Omega_H = \omega / m\) becomes
\begin{equation}
u_{\text{sat}} = \frac{2\mu_{\text{sat}}}{\alpha}, \label{6.13}
\end{equation}
subject to the sub-extremal constraint \(0 \le u_{\text{sat}} < 1\). Substituting Eq. \eqref{6.13} into Eq. \eqref{6.11} determines the dimensionless spin required for superradiant saturation at mass ratio \(\mu_{\text{sat}}\),
\begin{equation}
\chi_{\text{sat}} = \frac{2u_{\text{sat}}}{1 + u_{\text{sat}}^2} = \frac{4\alpha\,\mu_{\text{sat}}}{\alpha^2 + 4\mu_{\text{sat}}^2}. \label{6.14}
\end{equation}

Equating the adiabatic trajectory Eq. \eqref{6.8} to the saturation boundary Eq. \eqref{6.14} yields
\begin{equation}
\frac{\alpha(\mu_{\text{sat}} - 1)}{\mu_{\text{sat}}^2} = \frac{4\alpha\,\mu_{\text{sat}}}{\alpha^2 + 4\mu_{\text{sat}}^2}. \label{6.15}
\end{equation}
Dividing Eq. \eqref{6.15} by \(\alpha > 0\) and clearing denominators produces
\begin{equation}
4\mu_{\text{sat}}^3 = (\mu_{\text{sat}} - 1)\left(\alpha^2 + 4\mu_{\text{sat}}^2\right) = \alpha^2\mu_{\text{sat}} - \alpha^2 + 4\mu_{\text{sat}}^3 - 4\mu_{\text{sat}}^2. \label{6.16}
\end{equation}
The cubic terms \(4\mu_{\text{sat}}^3\) cancel identically, leaving the exact quadratic equation
\begin{equation}
4\mu_{\text{sat}}^2 - \alpha^2\mu_{\text{sat}} + \alpha^2 = 0. \label{6.17}
\end{equation}
The discriminant of Eq. \eqref{6.17} is
\begin{equation}
\Delta(\alpha) = \alpha^4 - 16\alpha^2 = \alpha^2\left(\alpha^2 - 16\right), \label{6.18}
\end{equation}
which changes sign at the critical bifurcation value \(\alpha = 4\), corresponding to the incident wave frequency \(M_0\omega = m / 4\).

The relation in Eq. \eqref{6.18} partitions the adiabatic spin-up dynamics into three distinct physical regimes. In the high-frequency, peak-limited regime \(0 < \alpha < 4\) (meaning \(M_0\omega > m/4\)), the discriminant \(\Delta(\alpha)\) is negative and Eq. \eqref{6.17} admits no real roots. Therefore, the absorbing branch has no superradiant endpoint. If the incident wave is sustained and supplies sufficient energy, the mass can grow beyond the spin maximum. Differentiating Eq. \eqref{6.8} with respect to \(\mu\) shows that \(\chi(\mu)\) attains a unique maximum at \(\mu_{\text{peak}} = 2\) (where \(M = 2M_0\)) with peak spin
\begin{equation}
\chi_{\text{peak}} = \frac{\alpha}{4} = \frac{m}{4M_0\omega} < 1, \label{6.19}
\end{equation}
after which mass growth outpaces angular-momentum accretion and \(\chi(\mu)\) declines toward zero as \(\mu \to \infty\).

In the critical regime \(\alpha = 4\) (meaning \(M_0\omega = m/4\)), Eq. \eqref{6.17} possesses a double root at \(\mu_{\text{sat}} = 2\), for which \(u_{\text{sat}} = 1\) and \(\chi_{\text{sat}} = 1\). The critical point is a limiting endpoint of the sub-extremal trajectory. As \(\mu\to2^-\), the driving factor satisfies \(\omega-m\Omega_H=\omega(\sqrt{2}-1)(2-\mu)/2+\mathcal{O}((2-\mu)^2)\). If the prefactor in Eq. \eqref{6.4} remains bounded there, the endpoint cannot be attained in finite advanced time within this flux model. The near-extremal validity of the adiabatic approximation must nevertheless be checked separately. Non-perturbative characteristic-gluing studies of extremal horizons \cite{Czimek:2026cop,McSharry:2025iuz} concern distinct physical regimes and are not excluded by this argument.

In the low-frequency, superradiance-limited regime \(\alpha > 4\) (meaning \(M_0\omega < m/4\)), Eq. \eqref{6.17} admits two real roots greater than unity. The larger root violates \(u_{\text{sat}}<1\) and is inadmissible. Starting from \(\mu = 1\), the evolving black hole first encounters the smaller root,
\begin{equation}
\mu_{\text{sat}} = \frac{\alpha^2 - \alpha\sqrt{\alpha^2 - 16}}{8} = \frac{2}{1 + \sqrt{1 - 16/\alpha^2}}, \label{6.20}
\end{equation}
which lies strictly in the interval \(1 < \mu_{\text{sat}} < 2\). At this saturation point, both fluxes vanish in the model. For a smooth, finite prefactor, the trajectory approaches the sub-extremal equilibrium asymptotically and remains there if the same monochromatic forcing persists. Evaluating \(u_{\text{sat}} = 2\mu_{\text{sat}}/\alpha\) from Eq. \eqref{6.17} yields the exact identity \(1 + u_{\text{sat}}^2 = \frac{\alpha}{2}u_{\text{sat}}\), which reduces the saturation spin Eq. \eqref{6.14} to the elementary closed form
\begin{equation}
\chi_{\text{sat}} = \frac{2u_{\text{sat}}}{1 + u_{\text{sat}}^2} = \frac{4}{\alpha} = \frac{4M_0\omega}{m} < 1. \label{6.21}
\end{equation}

\begin{figure}
\centering
\includegraphics[width=0.60\textwidth]{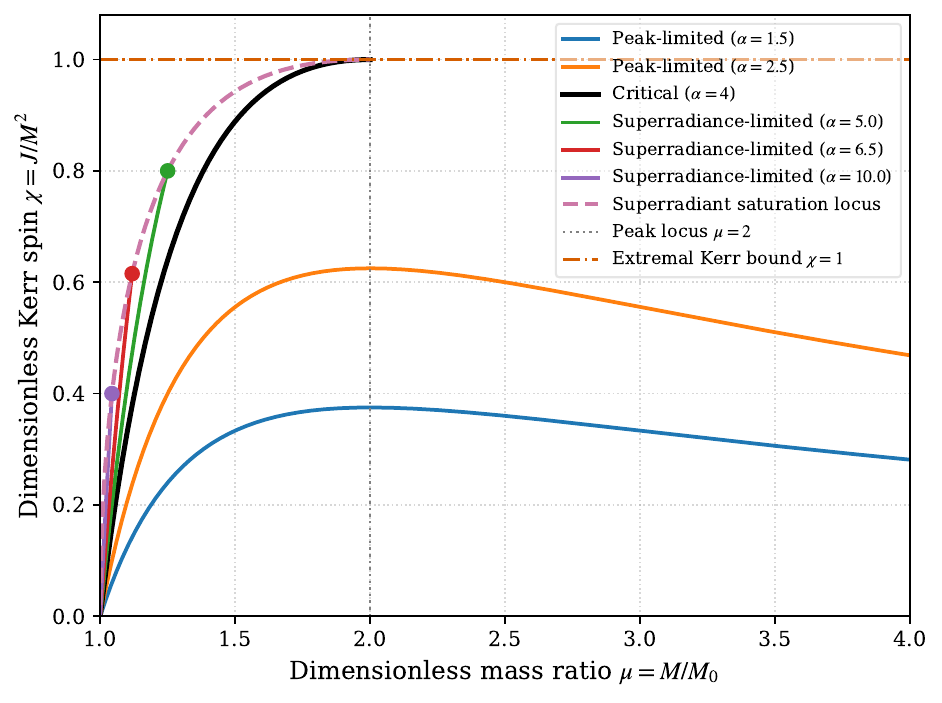}
\caption{Model-independent adiabatic spin-up trajectories \(\chi(\mu) = \alpha(\mu - 1)/\mu^2\) from Eq. \eqref{6.8} across all three dynamical regimes. High-frequency curves (\(\alpha < 4\)) peak at \(\mu = 2\) and decline without encountering superradiance, the critical curve (\(\alpha = 4\)) approaches the extremal Kerr limit at \((\mu, \chi) = (2, 1)\), and low-frequency curves (\(\alpha > 4\)) terminate on the superradiant saturation locus Eq. \eqref{6.20} with \(\chi_{\text{sat}} = 4/\alpha\).}
\label{fig:spinup_trajectories}
\end{figure}

Unifying Eqs. \eqref{6.19} and \eqref{6.21} across all positive frequencies gives the supremum of the dimensionless spin in the fixed-frequency adiabatic model,
\begin{equation}
\chi_{\max}(\alpha) = \min\!\left(\frac{\alpha}{4},\, \frac{4}{\alpha}\right) \le 1. \label{6.22}
\end{equation}
The bound in Eq. \eqref{6.22} excludes overspinning within the stated adiabatic flux model, consistent with covariant variational analyses \cite{Sorce:2017dst,Ahmad:2025kjg}. It is not a proof of weak cosmic censorship in the full nonlinear evolution. Achieving near-extremal rotation from a monochromatic wave requires tuning the incident frequency to the critical value \(\omega = m / (4M_0)\), which for the quadrupolar \(m = 2\) mode corresponds to \(M_0\omega = 1/2\). Figure \ref{fig:spinup_trajectories} presents the resulting family of adiabatic spin-up trajectories across all three regimes, highlighting the sharp bifurcation at \(\alpha = 4\), the high-frequency turnover at \(\mu = 2\), and the superradiant termination curve for \(\alpha > 4\).

\section{Limiting Regimes, Consistency Analysis, and Physical Implications} \label{sec7}
\subsection{Cross-Consistency Between Perturbative and Adiabatic Frameworks}
A fundamental requirement of our unified formalism is that the nonlinear adiabatic trajectory derived in Section \ref{sec6} must smoothly recover the second-order perturbative spin-up of Section \ref{sec5} in the weak-absorption limit \(\delta M / M_0 \ll 1\). Setting \(M = M_0 + \delta M\) with \(\delta M = \mathcal{O}(\epsilon^2)\) implies \(\mu = 1 + \delta M/M_0\), where here \(\delta M\) is the mass increase along the adiabatic trajectory. The orders below refer to expanding that trajectory, not to omitted higher-order physical fluxes. Substituting this expansion into the exact trajectory Eq. \eqref{6.8} yields
\begin{equation}
\chi = \alpha\,\frac{\delta M / M_0}{\left(1 + \delta M / M_0\right)^2} = \frac{m}{M_0\omega}\,\frac{\delta M}{M_0}\left[1 + \mathcal{O}\!\left(\frac{\delta M}{M_0}\right)\right] = \frac{m}{\omega}\,\frac{\delta M}{M_0^2} + \mathcal{O}(\epsilon^4). \label{7.1}
\end{equation}
Invoking the monochromatic flux-balance relation \(\delta J = (m/\omega)\,\delta M\) from Eq. \eqref{5.7} converts Eq. \eqref{7.1} directly into
\begin{equation}
\chi = \frac{\delta J}{M_0^2} + \mathcal{O}(\epsilon^4), \label{7.2}
\end{equation}
which agrees with the monochromatic limit of the perturbative spin parameter Eq. \eqref{5.15} obtained from the second-order odd-parity dipole metric reconstruction.

\subsection{Asymptotic Limits and Horizon-Area Doubling}
Examining the extreme limits of the parameter \(\alpha = m / (M_0\omega)\) provides further physical verification of Eqs. \eqref{6.8}, \eqref{6.20}, and \eqref{6.22}. In the strictly axisymmetric limit \(m = 0\), we have \(\alpha = 0\) and Eq. \eqref{6.8} enforces
\begin{equation}
\chi(\mu) = 0, \label{7.3}
\end{equation}
for every \(\mu \ge 1\), recovering the exact axisymmetric no-go theorem of Section \ref{sec2} across the entire nonlinear evolution.

In the high-frequency limit \(\alpha \to 0^+\) (corresponding to \(M_0\omega \gg m\)), each absorbed gravitational-wave quantum carries negligible angular momentum relative to its energy (\(m/\omega \ll M_0\)). From Eq. \eqref{6.22}, the maximum achievable spin vanishes linearly with \(\alpha\),
\begin{equation}
\chi_{\max}(\alpha) = \frac{\alpha}{4} = \frac{m}{4M_0\omega}. \label{7.4}
\end{equation}
confirming that mass growth overwhelms angular-momentum accretion at high frequencies.

In the opposite low-frequency limit \(\alpha \to +\infty\) (corresponding to \(M_0\omega \ll m\)), the absorbing branch reaches its saturation boundary after a small mass increase, without fixing the elapsed time. Expanding the exact saturation mass ratio Eq. \eqref{6.20} for \(\alpha \gg 4\) yields
\begin{align}
\mu_{\text{sat}}(\alpha) &= \frac{2}{1 + \left[1 - \frac{8}{\alpha^2} + \mathcal{O}\!\left(\alpha^{-4}\right)\right]} = 1 + \frac{4}{\alpha^2} + \mathcal{O}\!\left(\alpha^{-4}\right), \label{7.5} \\
\chi_{\text{sat}}(\alpha) &= \frac{4}{\alpha}. \label{7.6}
\end{align}
The relations in Eqs. \eqref{7.5} and \eqref{7.6} reveal that a low-frequency gravitational wave halts spin-up after depositing only a tiny fractional mass \((M_{\rm sat}-M_0)/M_0=4/\alpha^2+\mathcal{O}(\alpha^{-4})\), leaving the black hole with a small saturation spin \(\chi_{\text{sat}} = 4/\alpha \ll 1\).

\begin{figure}
\centering
\includegraphics[width=0.48\textwidth]{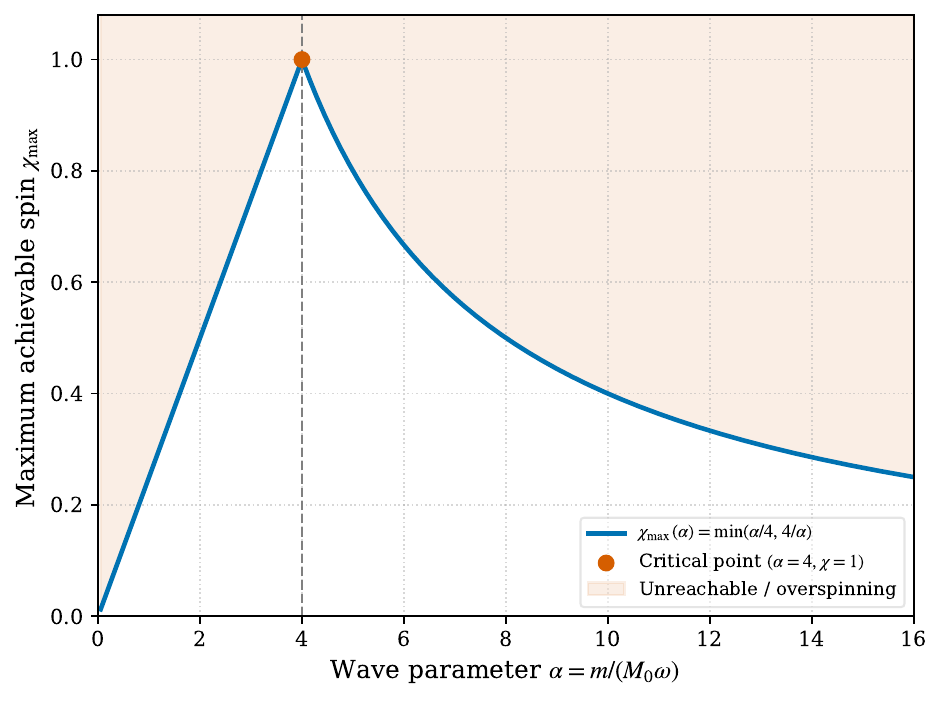}
\includegraphics[width=0.48\textwidth]{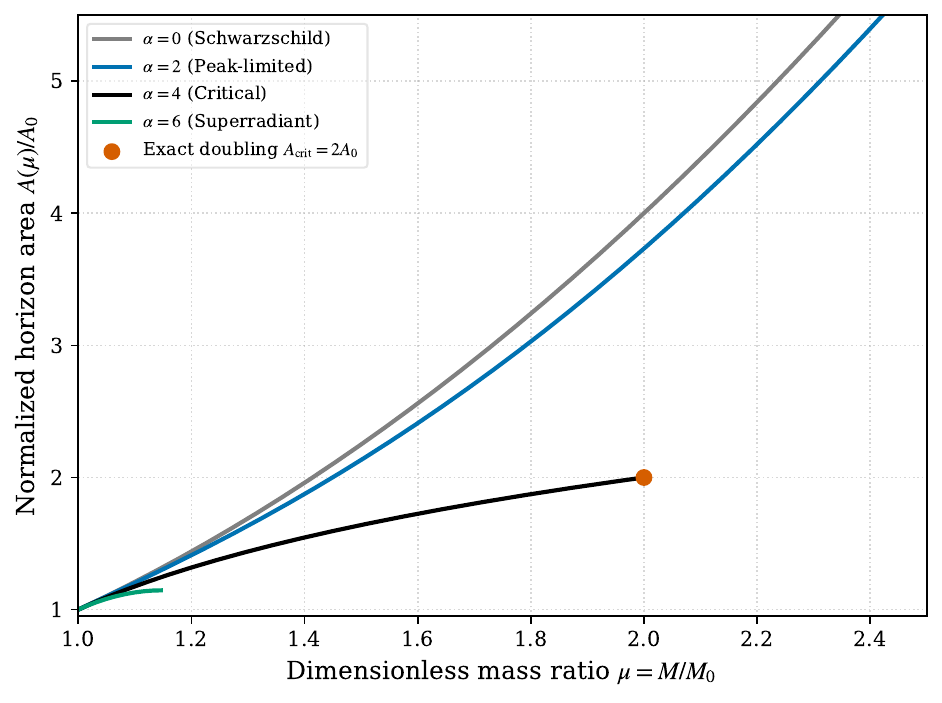}
\caption{Unified spin-up bound and horizon-area thermodynamics. Panel (a) displays the maximum achievable dimensionless spin \(\chi_{\max}(\alpha) = \min(\alpha/4, 4/\alpha)\) from Eq. \eqref{6.22}, exhibiting a sharp cusp at \(\alpha = 4\) and the Kerr spin bound. Panel (b) plots the normalized event horizon area \(A(\mu)/A_0\) from Eq. \eqref{7.7} along representative trajectories, confirming monotonic area growth and exact doubling \(A_{\text{crit}} = 2A_0\) at the critical extremal limit.}
\label{fig:bound_area}
\end{figure}

Evaluating the event horizon area \(A(M, \chi) = 8\pi M r_+(M, \chi)\) along the trajectory Eq. \eqref{6.8} provides a sharp thermodynamic test at the critical bifurcation \(\alpha = 4\). Using Eq. \eqref{6.2} with \(M = M_0\mu\), the horizon area normalized to the initial Schwarzschild area \(A_0 = 16\pi M_0^2\) is
\begin{equation}
\frac{A(\mu)}{A_0} = \frac{\mu^2}{2}\left(1 + \sqrt{1 - \chi(\mu)^2}\right). \label{7.7}
\end{equation}
At the critical bifurcation \(\alpha = 4\), where the black hole approaches the extremal state \(\mu_{\text{sat}} = 2\) and \(\chi_{\text{sat}} = 1\), Eq. \eqref{7.7} evaluates to
\begin{equation}
\lim_{\mu \to 2^-} \frac{A(\mu)}{A_0} = \frac{2^2}{2}\left(1 + 0\right) = 2, \label{7.8}
\end{equation}
showing that the horizon area doubles exactly (\(A_{\text{crit}} = 2A_0\)) in approaching the critical extremal limit, in full compliance with the second law Eq. \eqref{6.9}. Figure \ref{fig:bound_area} displays the unified maximum-spin bound Eq. \eqref{6.22} alongside the monotonic horizon-area evolution Eq. \eqref{7.7}, highlighting the cusp at \(\alpha = 4\) and the exact area doubling at \((\mu, \chi) = (2, 1)\).

\subsection{Domain of Validity and Physical Scope}
Understanding where the adiabatic and perturbative approximations cease to hold delineates the physical scope of our framework. Near the critical extremal limit \(\chi \to 1^-\) at \(\alpha = 4\), the surface gravity \(\kappa=\sqrt{1-\chi^2}/[2M(1+\sqrt{1-\chi^2})]\) tends to zero, and the Kerr quasinormal-mode spectrum develops a branch of long-lived, zero-damped modes whose decay timescale \(\tau_{\text{ZDM}} \sim \kappa^{-1}\) diverges \cite{Gajic:2024xrn,Black:2026fjp}. The adiabatic timescale separation \(\tau_{\text{evol}} \gg \tau_{\text{QNM}}\) therefore requires
\begin{equation}
\frac{M}{|\dot{M}_H|} \gg \frac{1}{\kappa(M, \chi)} = \frac{2M\left(1 + \sqrt{1 - \chi^2}\right)}{\sqrt{1 - \chi^2}}. \label{7.9}
\end{equation}
If the dimensionless mass flux remains of order \(\epsilon^2\) without additional suppression, the mass-based condition becomes marginal when \(1-\chi^2=\mathcal{O}(\epsilon^4)\). This estimate is not universal because the superradiant factor and flux prefactor may themselves scale with the distance to extremality. The spin and surface gravity must also vary slowly over the relaxation time, for example \(|d\kappa/dv|\ll\kappa^2\). A near-extremal calculation including the relevant long-lived modes is needed to determine the validity boundary \cite{Iuliano:2024ogr}.

\begin{figure}
\centering
\includegraphics[width=0.60\textwidth]{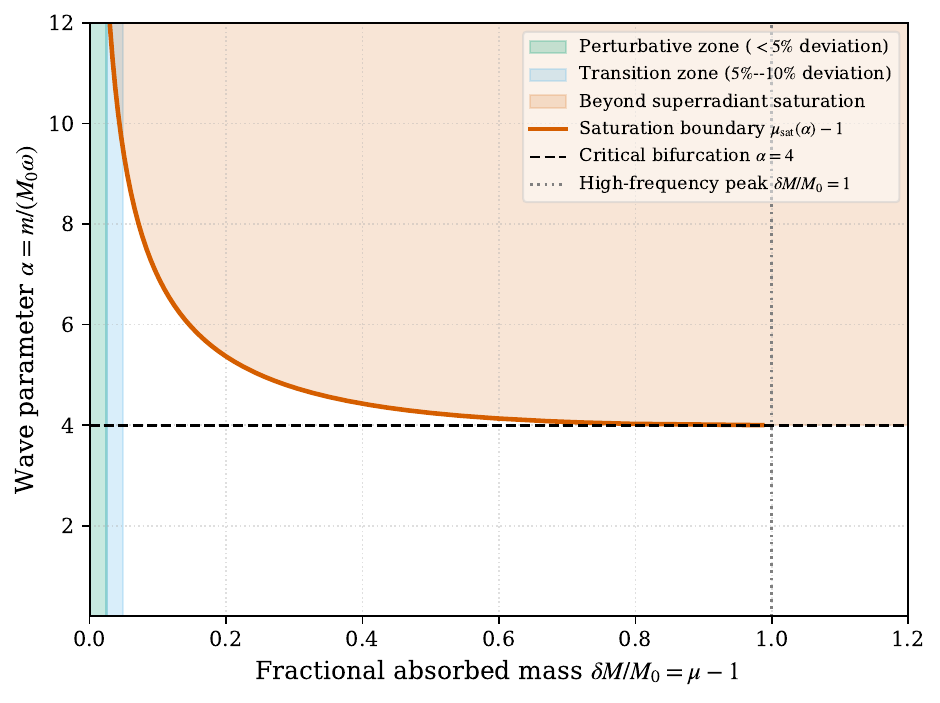}
\caption{Validity map in the \((\delta M / M_0, \alpha)\) plane linking the second-order perturbative regime of Section \ref{sec5} to the nonlinear adiabatic Kerr evolution of Section \ref{sec6}. Shaded vertical bands indicate where the linearized spin \(\chi_{\text{lin}} = \alpha(\delta M / M_0)\) has relative errors below \(5\%\) and \(10\%\) with respect to Eq. \eqref{6.8}, since the relative error is \(2(\mu-1)+(\mu-1)^2\), while the dashed and solid curves mark the critical bifurcation \(\alpha = 4\) and the superradiant saturation boundary \(\mu_{\text{sat}}(\alpha) - 1\) for \(\alpha > 4\).}
\label{fig:regime_map}
\end{figure}

For a slowly chirping, locally narrow-band incident wave with the same azimuthal index, the leading adiabatic differential relation becomes
\begin{equation}
\frac{dJ}{dM} = \frac{m}{\omega(v)}. \label{7.10}
\end{equation}
For positive absorption, differentiation of Eq. \eqref{6.1} shows that spin increases only if \(m/\omega(v)>2M\chi\). Together with absorption, this gives the frequency window \(m\Omega_H<\omega(v)<m/(2M\chi)\) for nonzero sub-extremal spin. The window narrows near extremality, and the optimal chirp need not be monotonic because \(M\) also evolves. For broadband or multi-mode radiation, one must sum the individual energy and angular-momentum fluxes rather than use a single carrier frequency. Total-transmission resonances \cite{Chen:2026ane} can change the time dependence while preserving Eq. \eqref{6.8} if the flux ratio is unchanged. Higher-order gravitational corrections \cite{Vu:2026ypc} may change that ratio, and their effect must be calculated separately. Figure \ref{fig:regime_map} summarizes the quantitative handoff between our two analytical regimes in the \((\delta M / M_0, \alpha)\) plane, delineating where the linearized perturbative spin from Eq. \eqref{7.1} accurately approximates the adiabatic trajectory Eq. \eqref{6.8} and where superradiant saturation bounds the accessible parameter space.

\section{Conclusions} \label{sec8}
We developed an analytical framework for spinning up an initially Schwarzschild black hole by vacuum gravitational-wave absorption. Conservation of Komar angular momentum gives an exact obstruction to spin-up under axial symmetry. At second order, the odd-parity dipole equations describe the axial angular-momentum charge in a fixed first-order gauge. The canonical horizon flux fixes the physical torque, and the integrated mass and angular-momentum fluxes determine the stationary slow-Kerr metric after a localized wavepacket under the stated decay conditions.

For sustained monochromatic forcing, the adiabatic flux ratio yields the trajectory \(\chi(\mu)=\alpha(\mu-1)/\mu^2\), which recovers the perturbative result in the monochromatic weak-absorption limit. The critical parameter \(\alpha=4\) separates peak-limited and superradiance-limited evolution. The resulting supremum \(\chi_{\max}=\min(\alpha/4,4/\alpha)\) excludes overspinning within the adiabatic model, with exact area doubling at the formal critical endpoint. Attainability arbitrarily close to extremality depends on the validity of the instantaneous Kerr approximation.

Future work could examine optimal chirping or multi-mode forcing and near-extremal relaxation \cite{Iuliano:2024ogr,Black:2026fjp}, derive higher-order Kerr flux corrections \cite{Loutrel:2020wbw,Vu:2026ypc}, and extend the analysis to rotating black holes with a cosmological horizon or electromagnetic fields \cite{Gajic:2024xrn,Ji:2026ajw}.

\begin{acknowledgments}
R. P. and A. \"O. would like to acknowledge networking support of the COST Actions CA22113 - Fundamental challenges in theoretical physics (THEORY-CHALLENGES), CA23130 - Bridging high and low energies in search of quantum gravity (BridgeQG), CA23115 - Relativistic Quantum Information (RQI) , CA24139 - Superfluid Condensates in Astrophysics and Laboratory Experiments (SCALES), and CA24149 - Extreme Plasma Network for Advanced Discovery (EXPAND), which are all funded by COST (European Cooperation in Science and Technology). R. P. and A. \"O. would like to thank EMU, T\"UB\.ITAK, ULAKB\.IM (T\"urkiye), and SCOAP$^3$ (Switzerland) for their support. R. P. is also grateful to OpenAI for providing a complimentary access to ChatGPT through its programme for academic researchers
\end{acknowledgments}

\section*{AI disclosure statement}
The original research concept, scientific objectives, and foundational theoretical framework were conceived and formulated by the authors. Google Gemini Neon 4  was used under the authors' direction to assist in organizing the literature search, exploration and discussion of additional theoretical scenarios, figure preparations, and the manuscript's organization. All AI-assisted outputs were critically reviewed and evaluated, independently verified, and revised by the authors when necessary. The authors take full responsibility for the originality, scientific accuracy, interpretations, and integrity of the manuscript.

\bibliography{ref}

\end{document}